\documentclass[11pt,twoside,a4paper,cmspaper,final,collab]{cms-tdr}
\def\svnVersion{b7063f6-D}\def\svnDate{2026/11/27}\def\cmsCernNoTag{CERN-EP-2026-307}\def\cmsCernDate{\today}\def\cmsMessage{Submitted to Reports on Progress in Physics}
\begin{document}\cmsNoteHeader{BPH-26-005}

\hyphenation{pseu-do-ex-per-i-ment}
\hyphenation{had-ron-i-za-tion}
\hyphenation{cal-or-i-me-ter}
\setlength{\emergencystretch}{3em}

\newcommand{\order}[1]{\mathcal{O}(#1)}
\newcommand{\ltx}[1]{\ensuremath{{<}10^{-#1}}}

\newcommand{\CP}{\ensuremath{C\!P}\xspace}
\newcommand{\sinTwoBeta}{\ensuremath{\sin{2\beta}}\xspace}

\newcommand{\Dm}{\ensuremath{\Delta m}\xspace}
\newcommand{\DG}{\ensuremath{\Delta \Gamma}\xspace}
\newcommand{\Dms}{\ensuremath{\Delta m_{\PQs}}\xspace}
\newcommand{\DGs}{\ensuremath{\Delta \Gamma_{\PQs}}\xspace}
\newcommand{\mB}{\ensuremath{m_{\jpsi\Ks}}\xspace}

\newcommand{\Dtag}{\ensuremath{\mathcal{D}_\text{tag}}\xspace}
\newcommand{\etag}{\ensuremath{\epsilon_\text{tag}}\xspace}
\newcommand{\wtag}{\ensuremath{\omega_\text{tag}}\xspace}
\newcommand{\Ptag}{\ensuremath{P_\text{tag}}\xspace}
\newcommand{\Atag}{\ensuremath{A_\text{tag}}\xspace}
\newcommand{\Aprod}{\ensuremath{A_\text{prod}}\xspace}
\newcommand{\sDNN}{\ensuremath{s^\text{DNN}}\xspace}
\newcommand{\smeas}{\ensuremath{s^\text{meas}}\xspace}
\newcommand{\sigmaeff}{\ensuremath{\sigma_\text{eff}}\xspace}
\newcommand{\sigmastat}{\ensuremath{\sigma_\text{stat}}\xspace}
\newcommand{\thetaTwoD}{\ensuremath{\theta_\text{2D}}\xspace}
\newcommand{\Ntag}{\ensuremath{N_\text{tag}}\xspace}
\newcommand{\Ntot}{\ensuremath{N_\text{tot}}\xspace}
\newcommand{\Aobs}{\ensuremath{A^\text{obs}_{\CP}}\xspace}
\newcommand{\mfit}{\ensuremath{m^\text{fit}_{\jpsi\Pgp\Pgp}}\xspace}
\newcommand{\JohnsonSU}{\ensuremath{S_\text{U}}\xspace}
\newcommand{\Dtimeeff}{\ensuremath{\mathcal{D}_{\text{time},\text{eff}}}\xspace}
\newcommand{\Dmsd}{\ensuremath{\Delta m_{(\PQs)}}\xspace}
\newcommand{\DGsd}{\ensuremath{\Delta\Gamma_{(\PQs)}}\xspace}

\newcommand{\B}{\ensuremath{\PB{}^{0}_{(\PQs)}}\xspace}
\newcommand{\Bbar}{\ensuremath{\PAB{}^{0}_{(\PQs)}}\xspace}
\newcommand{\Bs}{\ensuremath{\PBzs}\xspace}
\newcommand{\Bu}{\ensuremath{\PBp}\xspace}
\newcommand{\Bm}{\ensuremath{\PBm}\xspace}
\newcommand{\Bd}{\ensuremath{\PBz}\xspace}
\newcommand{\jpsi}{\ensuremath{\PJGy}\xspace}
\newcommand{\Ks}{\ensuremath{\PKzS}\xspace}
\newcommand{\mumu}{\ensuremath{\PGmp\PGmm}\xspace}
\newcommand{\pipi}{\ensuremath{\Pgpp\Pgpm}\xspace}
\newcommand{\BdjpsiKs}{\ensuremath{\Bd \to \jpsi\, \Ks}\xspace}
\newcommand{\BsjpsiKs}{\ensuremath{\Bs \to \jpsi\, \Ks}\xspace}
\newcommand{\BujpsiK}{\ensuremath{\Bu \to \jpsi\,\PKp}\xspace}
\newcommand{\BjpsiKs}{\ensuremath{\B \to \jpsi\, \Ks}\xspace}
\newcommand{\kstar}{{\HepParticleResonanceFull{\PK}{}{*}{892}{}{0}}\xspace}
\newcommand{\Bdjpsikstar}{\ensuremath{\Bd \to \jpsi\,\kstar}\xspace}

\newcommand{\cmeRunIII}{\ensuremath{\sqrt{s} = 13.6\TeV}\xspace}

\newcommand{\SBd}{\ensuremath{S_{\Bd}}\xspace}
\newcommand{\CBd}{\ensuremath{C_{\Bd}}\xspace}
\newcommand{\SBs}{\ensuremath{S_{\Bs}}\xspace}
\newcommand{\CBs}{\ensuremath{C_{\Bs}}\xspace}

\newcommand{\SBdWA}{\ensuremath{0.712 \pm 0.011}\xspace}
\newcommand{\SBdCKMfitter}{\ensuremath{0.757^{+0.012}_{-0.027}}\xspace}
\newcommand{\SBdUTfit}{\ensuremath{0.768 \pm 0.029}\xspace}

\newcommand{\SBdVal}{\ensuremath{0.711}}
\newcommand{\CBdVal}{\ensuremath{0.011}}
\newcommand{\SBsVal}{\ensuremath{-0.06}}
\newcommand{\CBsVal}{\ensuremath{-0.16}}

\newcommand{\SBdStatVal}{\ensuremath{0.013}}
\newcommand{\CBdStatVal}{\ensuremath{0.011}}
\newcommand{\SBsStatVal}{\ensuremath{0.19}}
\newcommand{\CBsStatVal}{\ensuremath{0.21}}

\newcommand{\SBdSystVal}{\ensuremath{0.009}}
\newcommand{\CBdSystVal}{\ensuremath{0.006}}
\newcommand{\SBsSystVal}{\ensuremath{0.01}}
\newcommand{\CBsSystVal}{\ensuremath{0.01}}

\newcommand{\SCBdRho}{\ensuremath{0.25}\xspace}
\newcommand{\SCBsRho}{\ensuremath{0.04}\xspace}
\newcommand{\SSRho}{\ensuremath{\ltx{2}}\xspace}
\newcommand{\CCRho}{\ensuremath{0.02}\xspace}
\newcommand{\SBdCBsRho}{\ensuremath{\ltx{2}}\xspace}
\newcommand{\SBsCBdRho}{\ensuremath{\ltx{2}}\xspace}

\newcommand{\SBdSystBias}{\ensuremath{0.001}}
\newcommand{\CBdSystBias}{\ltx{3}}
\newcommand{\SBsSystBias}{\ltx{2}}
\newcommand{\CBsSystBias}{\ensuremath{0.01}}

\newcommand{\SBdSystDG}{\ensuremath{0.005}}
\newcommand{\CBdSystDG}{\ensuremath{0.002}}
\newcommand{\SBsSystDG}{\ltx{2}}
\newcommand{\CBsSystDG}{\ltx{2}}

\newcommand{\SBdSystDm}{\ltx{3}}
\newcommand{\CBdSystDm}{\ensuremath{0.002}}
\newcommand{\SBsSystDm}{\ltx{2}}
\newcommand{\CBsSystDm}{\ltx{2}}

\newcommand{\SBdSystAprod}{\ensuremath{0.005}}
\newcommand{\CBdSystAprod}{\ensuremath{0.003}}
\newcommand{\SBsSystAprod}{\NA}
\newcommand{\CBsSystAprod}{\NA}

\newcommand{\SBdSystSig}{\ensuremath{0.001}}
\newcommand{\CBdSystSig}{\ensuremath{0.003}}
\newcommand{\SBsSystSig}{\ltx{2}}
\newcommand{\CBsSystSig}{\ltx{2}}

\newcommand{\SBdSystReso}{\ltx{3}}
\newcommand{\CBdSystReso}{\ltx{3}}
\newcommand{\SBsSystReso}{\ltx{2}}
\newcommand{\CBsSystReso}{\ltx{2}}

\newcommand{\SBdSystTag}{\ensuremath{0.006}}
\newcommand{\CBdSystTag}{\ensuremath{0.004}}
\newcommand{\SBsSystTag}{\ltx{2}}
\newcommand{\CBsSystTag}{\ltx{2}}

\newcommand{\SBdSystRegen}{\ltx{3}}
\newcommand{\CBdSystRegen}{\ltx{3}}
\newcommand{\SBsSystRegen}{\ltx{2}}
\newcommand{\CBsSystRegen}{\ltx{2}}

\newcommand{\LintVal}{\ensuremath{299}\xspace}
\newcommand{\LintValUnit}{\ensuremath{\LintVal\fbinv}\xspace}
\newcommand{\nEvt}{\ensuremath{1\,706\,561}\xspace}
\newcommand{\nBd}{\ensuremath{1\,466\,100 \pm 1\,400}\xspace}
\newcommand{\nBs}{\ensuremath{17\,200 \pm 300}\xspace}

\newcommand{\Nboot}{\ensuremath{5000}\xspace}

\newlength\cmsTabSkip\setlength{\cmsTabSkip}{1ex}
\ifthenelse{\boolean{cms@external}}{\providecommand{\cmsLeft}{upper\xspace}}{\providecommand{\cmsLeft}{left\xspace}}
\ifthenelse{\boolean{cms@external}}{\providecommand{\cmsRight}{lower\xspace}}{\providecommand{\cmsRight}{right\xspace}}

\cmsNoteHeader{BPH-26-005}
\title{Measurement of time-dependent \texorpdfstring{\CP}{CP} violation parameters in \texorpdfstring{\BjpsiKs}{B0(s) to J/psi K0S} decays in proton-proton collisions at \texorpdfstring{$\sqrt{s} = 13.6\TeV$}{sqrt(s) = 13.6 TeV}}
\titlerunning{Time-dependent \CP violation in \BjpsiKs decays}

\date{\today}

\abstract{
A measurement of time-dependent \CP violation parameters in \BdjpsiKs and \BsjpsiKs decays is presented, using proton-proton collision data collected with the CMS detector at the CERN LHC at $\sqrt{s} = 13.6\TeV$ during 2022--2026, corresponding to an integrated luminosity of 299\fbinv. The \CP-violating parameters $S$ and $C$, describing mixing-induced and direct \CP violation, respectively, are extracted from fits to the time-dependent \CP asymmetries, using samples of approximately 1.5 million reconstructed \Bd and $17\,000$ reconstructed \Bs signal candidates. The production flavor of the $\PB$ meson is determined using a dedicated flavor-tagging framework based on the Particle Transformer architecture, with opposite-side muon, electron, and jet taggers providing a tagging power of 1.6\% for \Bd decays, and an additional same-side tagger for \Bs decays increasing it to 8\%. The measured values are $S_{\BdjpsiKs} = 0.711 \pm 0.013\stat \pm 0.009\syst$,  $C_{\BdjpsiKs} = 0.011 \pm 0.011\stat \pm 0.006\syst$, $S_{\BsjpsiKs} = -0.06 \pm 0.19\stat \pm 0.01\syst$, and $C_{\BsjpsiKs} = -0.16 \pm 0.21\stat \pm 0.01\syst$.     The \Bd results have a precision comparable to that of the most precise previous measurement, and the \Bs results are the most precise to date.     All results are consistent with predictions based on the standard model.
}

\hypersetup{%
pdfauthor={CMS Collaboration},%
pdftitle={Measurement of time-dependent CP violation parameters in B0(s) to J/psi K0S decays in proton-proton collisions at sqrt(s) = 13.6 TeV},%
pdfsubject={CMS},%
pdfkeywords={CMS, B physics, CP violation, flavor, CKM, mixing}}

\maketitle

\section{Introduction}
\label{sec:intro}

In the standard model (SM), \CP violation (CPV) in the quark sector arises from a single irreducible complex phase in the Cabibbo--Kobayashi--Maskawa (CKM) matrix~\cite{Cabibbo:1963yz, Kobayashi:1973fv}, which governs charged-current weak interactions among quarks.
Precision measurements of \CP-violating observables in \B meson decays provide information on the CKM matrix and stringent tests of the SM description of flavor physics, offering sensitivity to contributions from physics beyond the SM over effective scales, ranging from $\order{10}\TeV$ to values far beyond the direct reach of collider searches, depending on the flavor structure~\cite{ref:UTfit25}.
Neutral \B mesons oscillate between particle and antiparticle states through \B--\Bbar mixing~\cite{ARGUS:1987xtv, CDF:2006imy}.
In decays to a common \CP eigenstate $f$, the interference between decays with and without mixing gives rise to time-dependent CPV, characterized by the asymmetry between the decay rates of mesons produced as \B and \Bbar,
\ifthenelse{\boolean{cms@external}}{
\begin{equation}
\begin{split}
    A_{\CP}(t) &=
    \frac{\Gamma_{\Bbar \to f}(t)-\Gamma_{\B \to f}(t)}
         {\Gamma_{\Bbar \to f}(t)+\Gamma_{\B \to f}(t)} \\
    &=
    \frac{S_f \sin(\Dm\, t) - C_f \cos(\Dm\, t)}
         {\cosh(\DG\, t/2) + D_f \sinh(\DG\, t/2)},
\end{split}
    \label{eq:acp}
\end{equation}
}{
\begin{equation}
    A_{\CP}(t) =
    \frac{\Gamma_{\Bbar \to f}(t)-\Gamma_{\B \to f}(t)}
         {\Gamma_{\Bbar \to f}(t)+\Gamma_{\B \to f}(t)}
    =
    \frac{S_f \sin(\Dm\, t) - C_f \cos(\Dm\, t)}
         {\cosh(\DG\, t/2) + D_f \sinh(\DG\, t/2)},
    \label{eq:acp}
\end{equation}
}
where $t$ is the proper decay time elapsed between the production and decay of the \B meson, and $\Dm = m_\mathrm{H} - m_\mathrm{L}$ and $\DG = \Gamma_\mathrm{L} - \Gamma_\mathrm{H}$ are the mass and decay-width differences of the neutral \B mass eigenstates, with H and L denoting the heavy and light eigenstates, respectively.
The coefficients $S_f$ and $C_f$ quantify mixing-induced and direct \CP violation, respectively, while $D_f$ governs the contribution of the decay-width difference.
By construction, the three coefficients obey the relation $S_f^2 + C_f^2 + D_f^2 = 1$, so that $D_f$ is fixed by the other two up to its sign, and the \CP-violating content of the asymmetry is fully characterized by $S_f$ and $C_f$, which are therefore the primary observables in this measurement.

Among the many $\PB$ meson decay modes accessible at hadron colliders, decays to final states containing a charmonium resonance decaying into a muon pair are particularly well suited for measurements of time-dependent \CP violation.
The \CP-violating parameters in the \BdjpsiKs decay have been measured with high precision at the $\PB$ factories and by the LHCb Collaboration~\cite{PhysRevLett.87.091801, PhysRevLett.87.091802, BaBar:2009byl, Belle:2012paq, PhysRevLett.115.031601, LHCb:2017mpa, LHCb:2023zcp, Belle-II:2024lwr}.
The most precise measurements for the \BdjpsiKs decay, obtained by the LHCb Collaboration using data collected in 2011--2018, are $S_{\BdjpsiKs} = 0.726 \pm 0.014$ and $C_{\BdjpsiKs} = 0.010 \pm 0.012$~\cite{LHCb:2023zcp}.
The \BdjpsiKs decay proceeds predominantly through the $\PQb \to \PQc\PAQc\PQs$ transition, whose amplitude is dominated by a single weak phase.
Neglecting subleading contributions suppressed by the relative sizes of the corresponding CKM elements, $S_{\BdjpsiKs} = \sin 2\beta$ and $C_{\BdjpsiKs} = 0$, where $\beta \equiv \arg[-(V_{\PQc\PQd}V_{\PQc\PQb}^*)/(V_{\PQt\PQd}V_{\PQt\PQb}^*)]$ is one of the angles of the CKM unitarity triangle~\cite{PDG} and $V_{ij}$ denotes the CKM matrix element coupling the up-type quark $i$ to the down-type quark $j$.
The resulting measurement of \sinTwoBeta provides an important constraint on the CKM parameters in global unitarity-triangle analyses.
At the current level of experimental precision, the theoretical uncertainty associated with neglecting subleading penguin contributions, estimated to be of the order of 0.01 in $S_{\BdjpsiKs}$~\cite{PhysRevLett.95.221804, Barel_2021, DeBruyn:2025rhk}, is becoming a limiting factor in the interpretation of the measurement.
This uncertainty can be constrained using input from topologically related decay modes~\cite{Fleischer:1999nz, PhysRevLett.95.221804}.

The \BsjpsiKs decay~\cite{CDF:2011BsJpsiKs} is related to \BdjpsiKs by flavor $\mathcal{SU}(3)$ symmetry and, more specifically, is its $U$-spin partner under the interchange of the $\PQd$ and $\PQs$ quarks.
In both decays, the amplitude consists of a dominant contribution and a subleading penguin contribution whose weak phase differs from that of the dominant one.
In the \Bd decay, the subleading contribution is suppressed by the relative size of the corresponding CKM factors, whereas in the \Bs decay these factors are of comparable magnitude and no such suppression occurs~\cite{Fleischer:1999nz}.
Through $U$-spin symmetry, the hadronic parameters describing this contribution in the two decays can be related~\cite{Fleischer:1999nz}, so that a measurement of \BsjpsiKs constrains the shift of $S_{\BdjpsiKs}$ from \sinTwoBeta~\cite{Barel_2021, DeBruyn:2025rhk}, even in the presence of sizable $\mathcal{SU}(3)$-breaking effects~\cite{PhysRevLett.95.221804, Ciuchini:2011kd}.
When the neutral-kaon mixing phase is neglected, as justified at the present experimental precision, the \BsjpsiKs decay also provides direct sensitivity to the weak phase $\beta_{\PQs} \equiv \arg[-(V_{\PQt\PQb}^*V_{\PQt\PQs})/(V_{\PQc\PQs}V_{\PQc\PQb}^*)]$.
The \CP asymmetries in \BsjpsiKs have previously been studied by the LHCb Collaboration, which measured $S_{\BsjpsiKs} = -0.08 \pm 0.41$ and $C_{\BsjpsiKs} = -0.28 \pm 0.42$ using data collected in 2011--2012~\cite{Aaij2015}.

This paper presents a measurement of time-dependent \CP violation in \BjpsiKs decays, with $\jpsi \to \mumu$ and $\Ks \to \pipi$, using proton-proton ($\Pp\Pp$) collision data at \cmeRunIII collected with the CMS detector at the CERN LHC during 2022--2026, corresponding to an integrated luminosity of \LintValUnit.
The \CP-violating parameters $S$ and $C$ for both decay modes are extracted from fits to the time-dependent \CP asymmetry.
For brevity, the final state is omitted from the subscripts of $S$ and $C$ hereafter, \ie $S_{\BdjpsiKs}$ and $S_{\BsjpsiKs}$ are denoted as \SBd and \SBs, respectively, and similarly for $C$.
The flavor of the $\PB$ meson at production, \ie whether it contained a $\PAQb$ or a $\PQb$ quark, is inferred using dedicated flavor-tagging algorithms, and the dilution of the observed asymmetry due to flavor mistagging and finite decay time resolution is accounted for in the extraction of the \CP-violating parameters.
The simultaneous measurement of both modes using the same data set provides a coherent and self-consistent probe of the SM flavor structure.
Throughout this paper, charge-conjugate states are implied, unless stated otherwise, and the symbol \B denotes either a \Bd or \Bs meson.

\section{The CMS detector and event reconstruction}
\label{sec:detector}

The CMS apparatus~\cite{CMS:2008xjf,CMS:2023gfb} is a multipurpose, nearly hermetic detector, designed to trigger on~\cite{CMS:2020cmk,CMS:2016ngn,CMS:2024aqx} and identify electrons, muons, photons, and (charged and neutral) hadrons~\cite{CMS:2020uim,CMS:2018rym,CMS:2014pgm}.
Its central feature is a superconducting solenoid of 6\unit{m} internal diameter, providing a magnetic field of 3.8\unit{T}.
Within the solenoid volume are a silicon pixel and strip tracker, a lead tungstate crystal electromagnetic calorimeter (ECAL), and a brass and scintillator hadron calorimeter (HCAL), each composed of a barrel and two endcap sections.
Forward calorimeters extend the pseudorapidity ($\eta $) coverage provided by the barrel and endcap detectors.
Muons are reconstructed using gas-ionization detectors interleaved with the layers of the steel flux-return yoke outside the solenoid.
More detailed descriptions of the CMS detector, together with a definition of the coordinate system used and the relevant kinematic variables, can be found in Refs.~\cite{CMS:2008xjf,CMS:2023gfb}.
Events of interest are selected using a two-tiered trigger system.
The first level, composed of custom hardware processors, uses information from the calorimeters and muon detectors to select events at a rate of around 110\unit{kHz} within a fixed latency of 4\mus~\cite{CMS:2020cmk}.
The second level, known as the high-level trigger, consists of a farm of processors running a version of the full event reconstruction software optimized for fast processing, and reduces the event rate to a few kHz before data storage~\cite{CMS:2016ngn,CMS:2024aqx}.

A particle-flow algorithm~\cite{CMS:2017yfk} reconstructs and identifies each individual particle in an event, with an optimized combination of information from the various elements of the CMS detector.
The energy of photons is obtained from the ECAL measurement.
The energy of an electron is determined from a combination of the electron momentum at the primary interaction vertex (PV) as determined by the tracker, the energy of the corresponding ECAL cluster, and the energy sum of all bremsstrahlung photons spatially compatible with originating from the electron track.
The energy of a muon is obtained from the curvature of the corresponding track.
The energy of a charged hadron is determined from a combination of the momentum measured in the tracker and the matching ECAL and HCAL energy deposits, corrected for the response function of the calorimeters to hadronic showers.
Finally, the energy of neutral hadrons is obtained from the corresponding corrected ECAL and HCAL energies.
Jets are clustered from these reconstructed particles using the anti-\kt algorithm~\cite{Cacciari:2008gp, Cacciari:2011ma} with a distance parameter of 0.4, after discarding charged particles originating from additional $\Pp\Pp$ interactions within the same or nearby bunch crossings (pileup)~\cite{CMS:2020ebo}.

The silicon tracker measures charged particles within the $\abs{\eta} < 3$ range.
During the LHC running period when the data used in this paper were recorded, the silicon tracker consisted of 1856 silicon pixel and 15\,148 silicon strip detector modules.
Details on the pixel detector can be found in Ref.~\cite{Phase1Pixel}.
For nonisolated particles of transverse momentum $1 < \pt < 10\GeV$ and $\abs{\eta} < 3$, the track resolutions are typically 1.5\% in \pt and 20--75\mum in the transverse impact parameter~\cite{DP-2020-049}.

Muons are measured in the range $\abs{\eta} < 2.4$, with detection planes made using four technologies: drift tubes, cathode strip chambers, resistive-plate chambers, and gas electron multipliers.
The efficiency to reconstruct and identify muons is greater than 96\%.
Matching muons to tracks measured in the silicon tracker results in a relative \pt resolution, for muons with \pt up to 100\GeV, of 1\% in the barrel and 3\% in the endcaps~\cite{CMS:2018rym}.

\section{Data samples and event selection}
\label{sec:selection}

Events are selected online by a high-rate dimuon trigger that is part of the CMS B-parking data stream~\cite{CMS:2024zhe}, requiring the leading and subleading muons to have \pt above 4 and 3\GeV, respectively, $\abs{\eta}<2.5$, a three-dimensional distance of closest approach below 5\unit{mm}, and a common-vertex fit probability above $0.5\%$.
The dimuon is further required to have $\pt > 4.9\GeV$ and invariant mass below 8.5\GeV.

Offline, \jpsi candidates are reconstructed from pairs of oppositely charged muons, each passing loose identification criteria~\cite{CMS:2018rym} and matched to a muon that triggered the event, satisfying $\pt > 4\GeV$ and $\pt > 3\GeV$ for the leading and subleading muon, respectively, both within $\abs{\eta} < 2.4$.
The two muons must originate from approximately the same position along the beam axis ($\abs{\Delta z} < 1\cm$), be angularly separated by $\Delta R = \sqrt{(\Delta\eta)^2 + (\Delta\phi)^2} > 0.03$, where $\phi$ is the azimuthal angle in radians, and form a common vertex with fit probability above $0.1\%$.
The dimuon mass is required to be within 150\MeV of the world-average \jpsi mass~\cite{PDG}, compared with a typical dimuon mass resolution of 20--25\MeV.

Candidate \Ks mesons are reconstructed~\cite{CMS:2010trk} by selecting pairs of oppositely charged tracks, assuming the pion mass, with each track having $\pt > 0.35\GeV$, $\abs{\eta} < 2.5$, and a transverse impact parameter significance of \mbox{$d_{xy}/\sigma_{d_{xy}}>2$}, where $d_{xy}$ is measured with respect to the beam spot, \ie the average position of the $\Pp\Pp$ interaction region, and $\sigma_{d_{xy}}$ is its uncertainty.
The \Ks candidate must have $\pt > 1.35\GeV$, a vertex fit probability above $1\%$, and a mass within $25\MeV$ of the world-average \Ks mass~\cite{PDG}, compared with a typical \Ks mass resolution of 4--6\MeV.
Its reconstructed momentum must also be well aligned in the transverse plane with the vector from the beam spot to the \Ks vertex, requiring $\cos\thetaTwoD > 0.998$, where $\thetaTwoD$ is the angle between these two directions.
The \Ks vertex is required to be displaced by at least 15 standard deviations from the beam spot in the transverse plane.

Finally, \B meson candidates are formed by combining a \jpsi candidate with a \Ks candidate and performing a kinematic vertex fit, in which the dimuon mass is constrained to the world-average \jpsi mass to improve the \B mass resolution.
The \B candidate is required to have $\pt > 8.5\GeV$, a vertex fit probability above $2\%$, and a transverse pointing angle satisfying $\cos\thetaTwoD > 0.997$, with $\thetaTwoD$ defined as for the \Ks candidate.
In addition, the \Ks proper decay time, computed from its transverse displacement with respect to the \B decay vertex, is required to exceed 1\unit{ps}.
To remove the contribution of the \Ks mass resolution, the \B mass is computed as
\begin{equation*}
  \mB = \mfit - m_{\Pgp\Pgp} + m_{\Ks},
\end{equation*}
where $\mfit$ is the mass from the kinematic vertex fit, $m_{\Pgp\Pgp}$ the \Ks mass from the \Ks vertex fit, and $m_{\Ks}$ the world-average \Ks mass~\cite{PDG}.
The resulting \mB is required to lie in the range 5.17--5.50\GeV.
The lower bound is chosen to suppress backgrounds from partially reconstructed decays, whereas the upper bound is set to retain the \Bs signal peak and provide a sufficiently large sideband for modeling the combinatorial background.

The proper decay time $t$ of the \B candidate is evaluated in the transverse plane as $t = m_{\PB}\, L_{xy}/\pt$, where $L_{xy}$ is the transverse displacement of the \B decay vertex from the PV, projected onto the direction of the \B transverse momentum, and $m_{\PB}$ is the world-average \Bd or \Bs mass, according to the signal hypothesis considered.
The PV associated with the \B candidate is selected as the reconstructed $\Pp\Pp$ collision vertex closest in three dimensions to the line passing through the \B decay vertex parallel to the \B momentum.
The transverse projection is used to avoid introducing sensitivity to the less precise longitudinal vertex position.
To suppress prompt backgrounds, the proper decay time is required to satisfy $t > 0.2\unit{ps}$, computed under the \Bd mass hypothesis.
The values of the offline selection requirements are chosen to maximize the expected statistical precision of the signal yield.
In the rare cases where multiple candidates are reconstructed in the same event, the one with the highest vertex fit probability is retained.
In total, \nEvt events are selected.

Simulated events are used to train the flavor-tagging algorithms and to provide auxiliary inputs for the signal-density evaluation and flavor-tagging calibration described below.
These samples are generated using the Monte Carlo event generator \PYTHIA 8.3~\cite{Bierlich:2022pfr}, incorporating the CP5 underlying event tune~\cite{Sirunyan:2019dfx}, and the NNPDF3.1 parton distribution function set at next-to-next-to-leading order accuracy~\cite{Ball:2017nwa}.
The $\PQb$ hadron decays are modeled with the \EVTGEN 1.6.0 package~\cite{ref:Lange01nim}, while final-state radiation is accounted for with \PHOTOS 215.5~\cite{ref:Barberio91cpc, ref:Barberio94cpc}.
The CMS detector's response is simulated using the \GEANTfour package~\cite{Agostinelli:2002hh}.
To address the impact of pileup, simulated minimum-bias events are superimposed onto the hard-scattering process, with a pileup distribution corresponding to each simulated data-taking period.
The simulated events are then reconstructed using the same software as for collision data.

\section{Decay time resolution calibration}
\label{sec:timeres}
The decay time uncertainty $\sigma_t$ is obtained by propagating the uncertainties associated with the vertex positions and the reconstructed momentum.
It is calibrated using a dedicated control sample selected with the same criteria as the signal sample, but without requirements on the decay time or pointing angle.
The sample contains a prompt combinatorial background component, in which the reconstructed candidate is compatible with originating from the PV, so that its measured decay time reflects only the decay time resolution, as well as long-lived contributions from genuine signal \B decays and combinatorial candidates containing displaced decay products.

The true decay time distribution is modeled as the sum of a prompt component, described by a Dirac delta function at $t=0$, and a long-lived component described by a sum of two exponential distributions with independent lifetimes.
The prompt component provides direct sensitivity to the decay time resolution: detector resolution broadens the otherwise zero-width distribution around $t=0$ and gives rise to candidates reconstructed at negative decay times.
The long-lived component accounts for the displaced contributions in the control sample and prevents them from biasing the resolution determination.
The resolution function is empirically parameterized as the sum of three zero-mean Gaussian distributions with fractions $f_{1,2,3}$, where $f_1+f_2+f_3=1$, and widths $\sigma_{1,2,3}$, and the observed distribution is obtained by convolving this resolution model with the true decay time distribution.
For all year-dependent calibrations and fits in this analysis, the data collected in 2025 and 2026 are combined and treated as a single data-taking period, hereafter referred to as 2025--26.
For each data-taking period, the sample is divided into ten bins of $\sigma_t$, each containing approximately the same number of candidates, and the decay time distributions in these bins are fitted simultaneously.
The two exponential lifetimes are shared across all bins, while the three Gaussian widths, two of the Gaussian fractions, the prompt fraction, and the relative fraction of the two long-lived components are left free in each bin.

For use in the time-dependent \CP analysis, the fitted Gaussian fractions $f_k$ and widths $\sigma_k$ in each $\sigma_t$ bin are used to compute the effective oscillation dilution factor $\Dtimeeff$ of that bin~\cite{Moser:393435},
\begin{equation}
    \Dtimeeff = \sum_{k=1}^{3} f_k\, \exp[-(\Dmsd\, \sigma_k)^2/2],
    \label{eq:dilution_eff}
\end{equation}
which quantifies the suppression of the observed \B oscillation amplitude due to finite decay time resolution.
The corresponding effective decay time uncertainty $\sigmaeff$ is defined as the width of a single-Gaussian resolution function producing the same oscillation dilution.
Since this effective resolution depends on the oscillation frequency, the calibration is performed separately for the \Bd and \Bs hypotheses, using \Dm and \Dms, respectively.
The resulting $\sigmaeff$ value in each bin is paired with the average $\sigma_t$ of the candidates in that bin, and the ten resulting $(\langle\sigma_t\rangle,\,\sigmaeff)$ pairs are used to derive a calibration function $\sigmaeff(\sigma_t)$ for each data-taking period and mass hypothesis.
The calibrated $\sigmaeff$ is typically 10--35\% larger than $\sigma_t$ for the \Bd hypothesis and 2--20\% larger for the \Bs hypothesis, corresponding to effective resolutions of about 70--90\unit{fs}.
Each candidate is then assigned the value of the corresponding calibration function at its per-event $\sigma_t$, and the resulting $\sigmaeff$ is used as the effective decay time uncertainty in the downstream time-dependent fit.
The finite-sample statistical uncertainty of the calibration functions is propagated as a systematic uncertainty in the \CP-violating parameters, as described in Section~\ref{sec:syst}.
The stability of the calibration as a function of decay time is verified in simulation, with no significant dependence observed.
The oscillation dilution factor, evaluated in the signal data sample after background subtraction, is compatible with unity for \Bd oscillations, whose period is much longer than the decay time resolution, and ranges from 0.3 to 0.5 for the much faster \Bs oscillations, depending on the data-taking period and detector conditions.

\section{Flavor tagging}
\label{sec:tagging}

The flavor of the \B meson at production is determined with dedicated flavor-tagging algorithms (taggers).
The taggers provide a binary \B or \Bbar flavor decision, with candidates for which no reliable decision is available considered as untagged.
The tagging efficiency is defined as $\etag = \Ntag/\Ntot$, where $\Ntag$ is the number of candidates assigned either flavor decision and $\Ntot$ is the total number of candidates in the considered sample.
The probability, $\wtag$, corresponds to the probability that the assigned flavor is incorrect.
The tagging dilution is defined as $\Dtag = 1-2\wtag$.
The tagging power is given by $\Ptag = \etag\Dtag^2$, and is used to quantify the effective statistical power of the sample relative to a perfectly tagged sample of the same size.
The mistag probability is evaluated on an event-by-event basis to maximize the sensitivity of the measurement.

Four independent algorithms are employed, grouped into opposite-side (OS) and same-side (SS) taggers.
In the dominant \bbbar production process at the LHC, the flavor of the signal \B meson is correlated with that of the other \PQb hadron in the event; the OS taggers exploit this correlation through its decay products.
Three OS algorithms are deployed: an OS-muon and an OS-electron tagger, which target semileptonic $\PB \to \ell \Pgn X$ decays of the opposite-side $\PQb$ hadron, and an OS-jet tagger, which performs a jet charge analysis on the opposite-side $\PQb$ jet.
The SS tagger instead exploits charge correlations between the signal meson and nearby charged-particle tracks produced during fragmentation, including those from excited \B meson decays.

In the absence of high-performance hadron identification, flavor-specific neutral-\B control channels cannot be reconstructed with sufficient yield for a precise calibration of the SS tagger, leaving residual uncertainties of the order of 10\% on the per-event mistag probability, as evaluated in simulation from the differences between the calibration channel, described below, and the signal channels.
The systematic uncertainty induced on the \CP-violating parameters by such a mistag uncertainty is proportional to the asymmetry amplitude: for the \BdjpsiKs mode, where $\SBd = \order{1}$, the resulting effect would far exceed the expected percent-level statistical precision of the measurement.
In contrast, for the \BsjpsiKs mode, the expected tree-level asymmetry is small ($\SBs \approx \sin(-2\beta_{\PQs}) \approx -0.04$)~\cite{ref:UTfit25, ref:Charles11prd, PDG} and the measurement is statistically limited, so the same relative mistag uncertainty translates into a negligible contribution to the total uncertainty.
The SS tagger is therefore deployed only for the \BsjpsiKs channel in this analysis.

All taggers are implemented as deep neural networks (DNNs) based on the Particle Transformer architecture~\cite{ref:parT}, which extends the standard transformer model by including physics-motivated quantities computed for each pair of input particles directly in the self-attention calculation.
For a pair of particles $i$ and $j$, these quantities are their angular separation $\Delta R_{ij}$, computed using the rapidity instead of the pseudorapidity, transverse momentum scale $k_{\mathrm{T},ij} = \min(p_{\mathrm{T},i},\,p_{\mathrm{T},j})\,\Delta R_{ij}$, momentum-sharing fraction $z_{ij} = \min(p_{\mathrm{T},i},\,p_{\mathrm{T},j})/(p_{\mathrm{T},i}+p_{\mathrm{T},j})$, and squared invariant mass $m^2_{ij}$, each transformed logarithmically.
These variables mirror those used in sequential jet clustering algorithms, providing the network with an inductive bias grounded in the physics of parton showers and hadronization.
All networks are trained within the \textsc{b-hive} framework~\cite{CMS-DP-2024-020} on simulated \BdjpsiKs, \BsjpsiKs, and \BujpsiK signal events.
The self-tagging \BujpsiK decay, in which the kaon charge identifies the \Bu flavor, is used to calibrate the taggers in data, as described below.
To reduce residual differences between the calibration and signal channels, \BujpsiK events are included in the training of all taggers, together with \BjpsiKs events for the OS taggers and \BsjpsiKs events for the SS tagger, which is applied only to \Bs signal candidates.
Each DNN returns a score $\sDNN$ between 0 and 1, which represents the predicted probability that the signal meson was produced as a \B rather than a \Bbar meson.
A candidate is tagged as a \B if $\sDNN > 0.52$ and as a \Bbar if $\sDNN < 0.48$, and is considered untagged otherwise, since the score then carries almost no flavor information.

The OS-lepton taggers search for a muon (electron) candidate satisfying $\pt > 2\GeV$ and $\abs{\eta} < 2.4\,(2.5)$, well separated from the signal \B candidate ($\Delta R > 0.4$), and passing dedicated soft-lepton identification requirements designed to suppress hadrons misidentified as leptons and, for the electron tagger, electrons originating from photon conversions~\cite{CMS:2024qyo, CMS-DP-2024-052}.
The longitudinal impact parameter with respect to the PV is required to satisfy $\abs{d_z} < 1\unit{cm}$.
The tagger DNN receives as input the charge, the output score of the corresponding soft-lepton identification algorithm, relative isolation, and impact parameter variables of the tagging lepton, together with the charge, impact parameters, track fit $\chi^2$, and hit multiplicity of up to five nearby tracks ordered by decreasing \pt within $\Delta R < 0.4$ and $\abs{d_z} < 0.5\unit{cm}$.
The limited track multiplicity suppresses pileup contamination while preserving the local event topology.
The relative isolation is defined as the scalar \pt sum of the particle-flow candidates within a cone of $\Delta R < 0.4\,(0.3)$ around the muon (electron), corrected for the pileup contribution and divided by the lepton \pt.
In the Particle Transformer, the lepton and the tracks form a single input sequence, with the lepton embedded separately from the tracks, and the pairwise features are computed for all pairs of elements in the sequence.

The OS-jet tagger identifies the opposite-side $\PQb$ jet as the jet with the highest \textsc{ParticleNet}~\cite{Qu:2019gqs} $\PQb$ tagging discriminant, subject to $\pt > 15\GeV$, $\abs{\eta} < 2.4$, and $\Delta R > 1$ from the signal \B candidate, as well as a minimum $\PQb$ tagging discriminant value of 0.2 to reject light-flavor jets.
The DNN receives as input jet-level quantities including the four-momentum, energy fractions associated with charged-hadron, neutral-hadron, electromagnetic, and pileup components, $\PQb$ tagging score, quark-gluon likelihood, and charged multiplicity, together with the kinematic, impact parameter, hit multiplicity, and pileup-discrimination variables of up to 30 tracks, consisting of the charged jet constituents and of the tracks within $\Delta R < 0.4$ of the jet axis satisfying $\abs{d_z} < 0.5\unit{cm}$ with respect to the PV.
Tracks from the signal decay are excluded from this list.

The SS tagger uses the charged-particle tracks in a cone of $\Delta R < 0.8$ around the signal \B candidate satisfying $\abs{d_z} < 0.3\unit{cm}$ with respect to the PV, with tracks from the signal decay excluded.
Up to 25 tracks, ordered by increasing $\abs{d_z}$, are provided as input alongside the signal \Bs kinematic variables.
The per-track input features include the charge, the momentum, impact parameters and their uncertainties, hit multiplicity, track fit $\chi^2$, and pileup-discrimination weight.
The network architecture is identical to that of the OS-jet tagger, with the jet-level variables removed.
Unlike the OS taggers, the SS tagger does not require a dedicated tagging object such as an identified lepton or a reconstructed jet, resulting in a pre-calibration tagging efficiency close to unity.

In the \BujpsiK calibration sample, where $\sDNN$ is the predicted probability of a \Bu meson, the tagged candidates are divided into bins of width 0.02 in $\sDNN$.
The \Bu and \Bm signal yields in each bin are extracted from a simultaneous fit to the invariant mass distributions of all bins, in which the signal and background shapes are common to all bins and only the yields are determined separately.
The measured fraction of \Bu mesons in each bin, $\smeas$, is then compared to $\sDNN$.
The relation between the two is modeled using Platt scaling~\cite{ref:platt}, in which $\smeas$ is fitted with the logistic function of a first-order polynomial in $\ln[\sDNN/(1-\sDNN)]$.
Several variants of this polynomial, differing in how its parameters are related between the $\sDNN < 0.5$ and $\sDNN > 0.5$ regions, are tested, and the best one is selected using the Bayesian information criterion~\cite{Schwarz_1978}.
The calibrated probability $s$ defines the per-event mistag probability, $\wtag = 1 - s$ for \B tags and $\wtag = s$ for \Bbar tags.

For all taggers, simulation-based correction factors are derived to account for residual differences between the \BujpsiK calibration channel and each signal mode.
The corrections are obtained from the difference between calibration functions determined independently in simulated \BujpsiK and signal samples, where the true flavor is known from generator-level information, and are applied to the per-event mistag probability.
The data calibration is performed independently for each tagger and data-taking period.
The simulation-based corrections are derived separately for the available simulated samples, with the 2024 corrections also applied to the 2025--26 data-taking period, for which no dedicated simulation is available.
The statistical uncertainties associated with the flavor tagging calibration procedure, as well as those associated with the correction factors, are propagated into the final result as described in Section~\ref{sec:syst}.

The OS taggers are applied sequentially: an OS-electron candidate is searched for only in events without an OS-muon candidate, and an OS-jet candidate only in events with neither.
When both an OS and the SS tagging decision are available for the same \BsjpsiKs event, they are combined using their calibrated mistag probabilities, assuming independent tagger responses.
If the two decisions disagree, the flavor assigned by the tagger with the smaller mistag probability is retained; the two mistag probabilities are combined to obtain the event-level mistag probability.

\begin{figure*}[!tb]
    \centering
    \includegraphics[width=.38\textwidth]{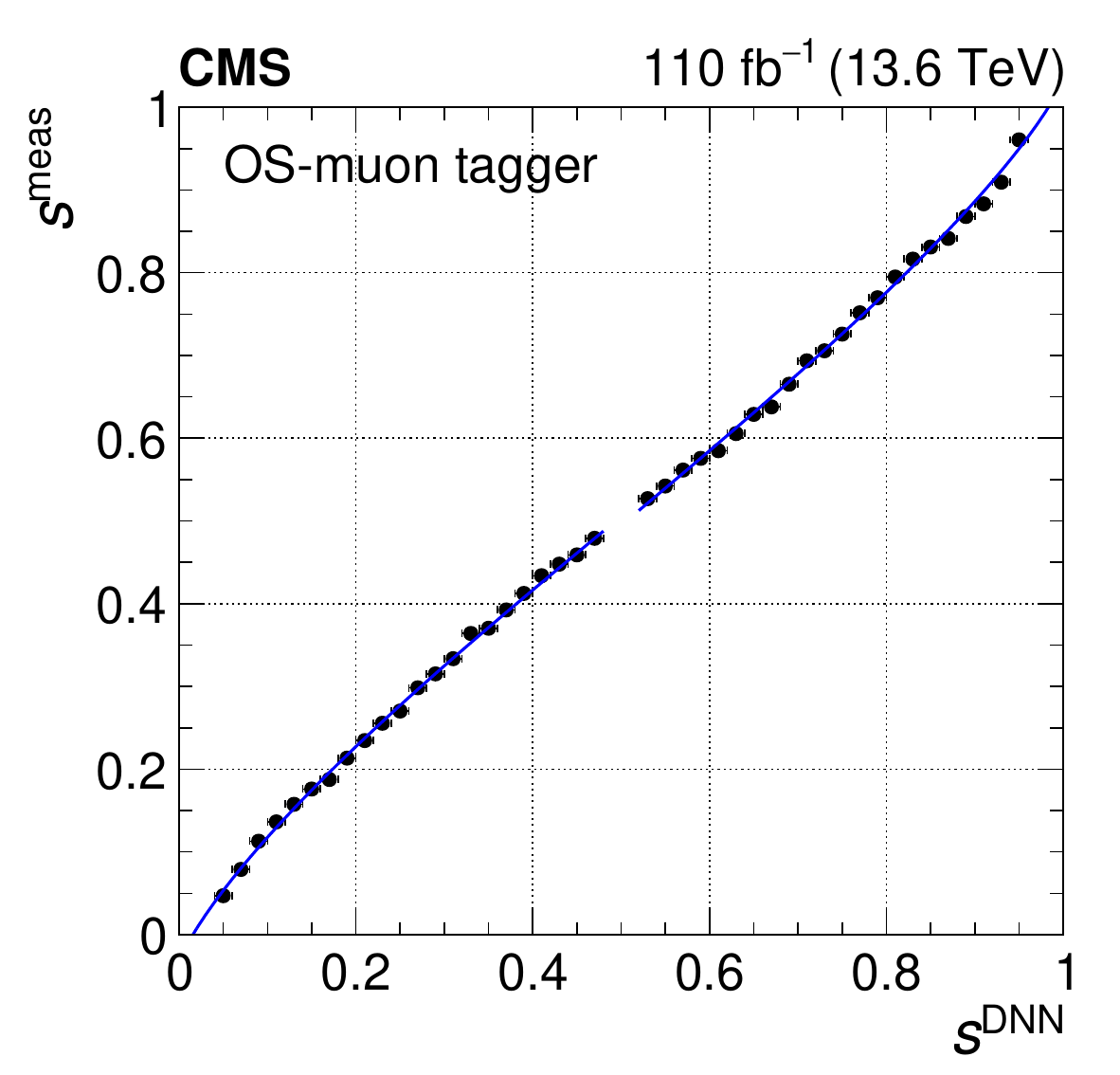}\hspace{.05\textwidth}
    \includegraphics[width=.38\textwidth]{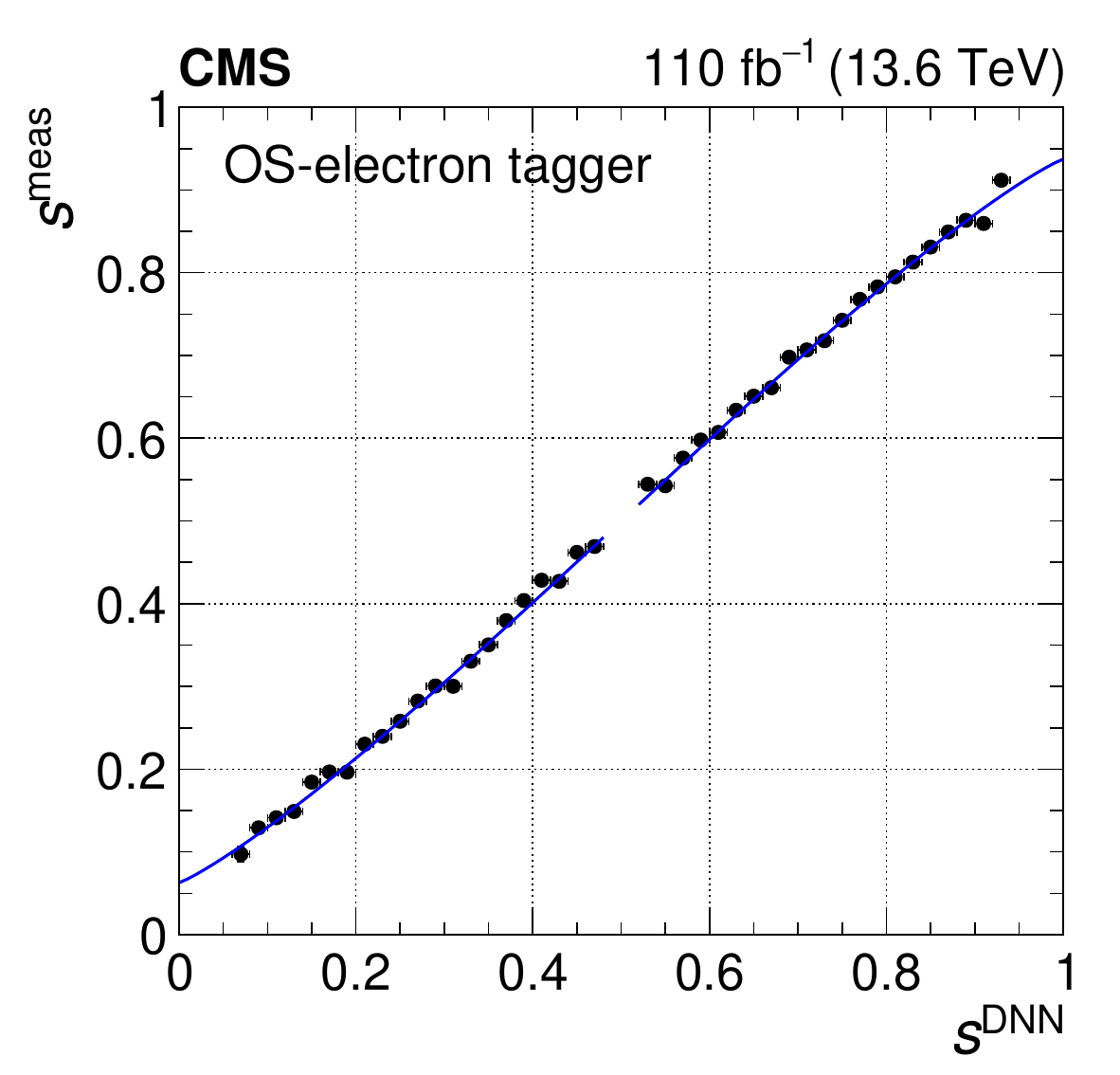}\\
    \includegraphics[width=.38\textwidth]{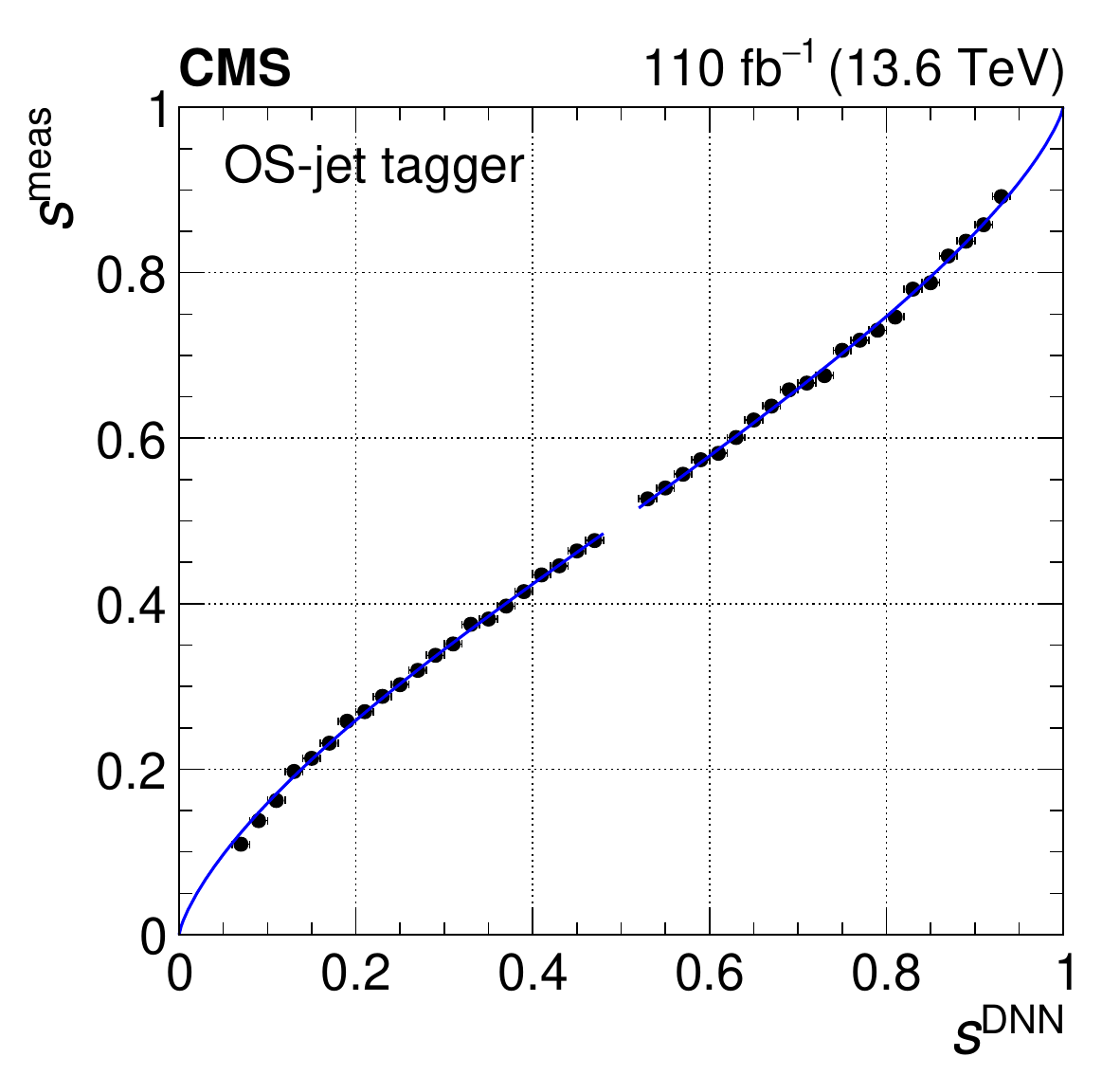}\hspace{.05\textwidth}
    \includegraphics[width=.38\textwidth]{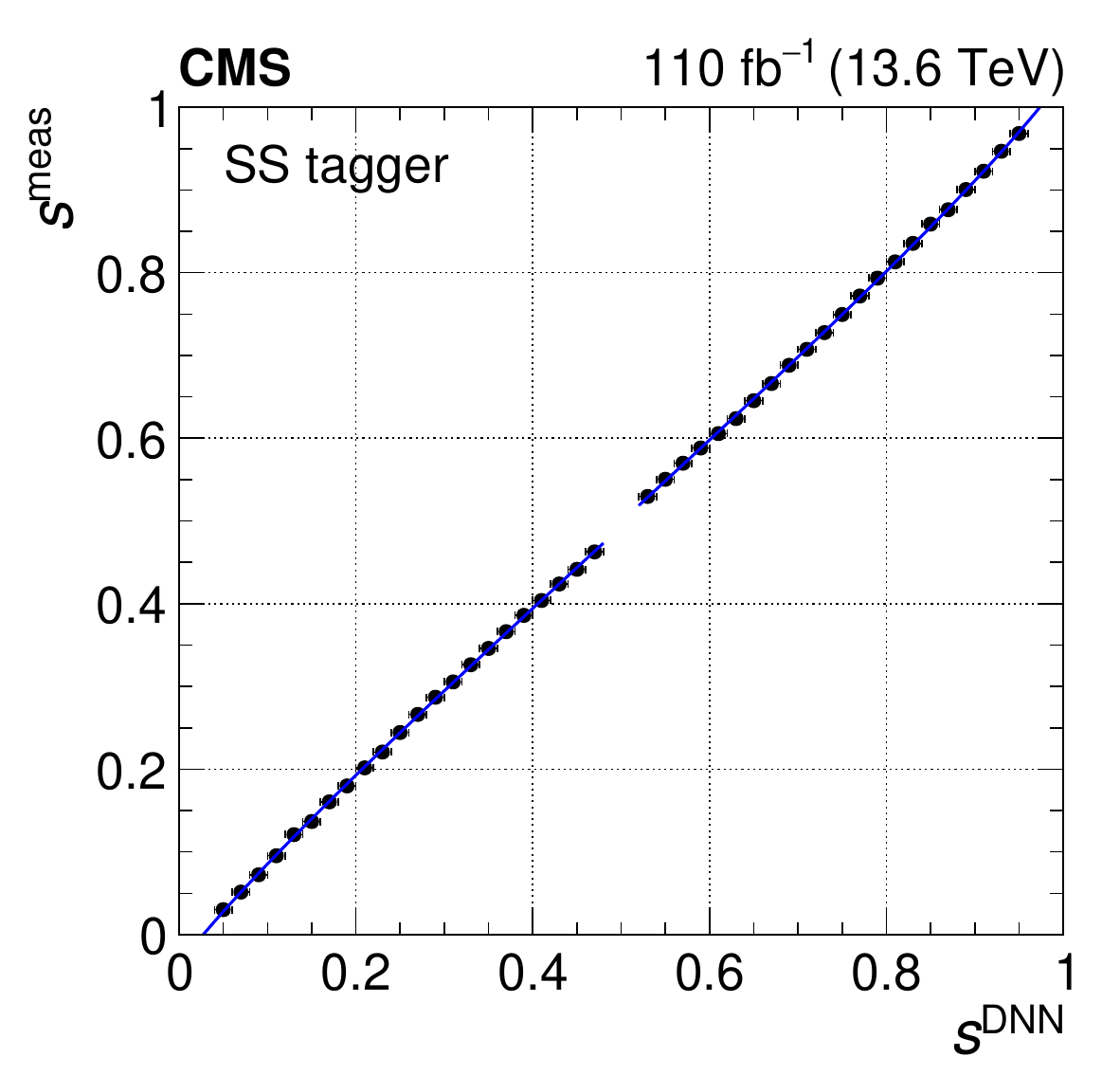}
    \caption{Results of the flavor tagging DNN score calibration fits on \BujpsiK decays for 2024 data, the largest data set, for the OS-muon (upper left), OS-electron (upper right), OS-jet (lower left), and SS (lower right) taggers. The measured fraction of \Bu mesons ($\smeas$) is plotted versus the \Bu probability predicted by the tagging algorithm ($\sDNN$). The solid line shows the results of the Platt scaling calibration fit to data.}
    \label{fig:tag}
\end{figure*}

The combined tagging performance, evaluated in the signal data sample after background subtraction, is $\Ptag = 1.6\%$ ($\etag = 13\%$, $\Dtag^2 = 0.13$) for the \BdjpsiKs mode and $\Ptag = 8\%$ ($\etag = 73\%$,  $\Dtag^2 = 0.11$) for the \BsjpsiKs mode, where the large difference reflects the additional contribution of the SS tagger for the latter.
The tagging performance for each data-taking period is summarized in Table~\ref{tab:tag-years}, while the calibration results in \BujpsiK data for the 2024 data-taking period are shown in Fig.~\ref{fig:tag}.
In the 2022 data-taking period, the OS-jet candidate is selected with the \textsc{DeepJet}~\cite{Bols:2020bkb} $\PQb$ tagging algorithm instead of \textsc{ParticleNet}, using the same minimum discriminant value.
This algorithm has a higher $\PQb$ jet efficiency but a lower purity, resulting in a higher \BdjpsiKs tagging efficiency with a lower dilution and a similar tagging power.
In the 2025--26 data-taking period, the \BdjpsiKs and \BsjpsiKs tagging powers are lower than in 2022--23 by roughly 20 and 10\%, respectively, mostly driven by the degradation of the inner tracker efficiency and resolution, which started in 2024 and reduces both the tagging efficiency and the dilution of the tagging algorithms.
The \BujpsiK sample is also used to measure the OS tagging efficiency asymmetry \Atag, defined as the difference between the \Bbar and \B tagging efficiencies divided by their sum, which is found to be $(\text{0.01} \pm \text{0.08})\%$.
The SS tagging efficiency asymmetry is not measured as it is expected to be negligible compared to the precision of the \Bs measurement. 

\begin{table}[!tb]
    \centering
    \topcaption{Calibrated tagging performance evaluated in the \BjpsiKs data sample for different data-taking periods. The average squared tagging dilution $\Dtag^2$ is obtained from the measured tagging efficiency \etag and tagging power \Ptag.}
    \ifthenelse{\boolean{cms@external}}{\setlength{\tabcolsep}{5pt}}{}
    \begin{tabular}{ccccc}
        \rule[-1.8ex]{0pt}{0pt}%
        Decay mode & Period & $\etag\,[\%]$ & $\Dtag^2\,$ & $\Ptag\,[\%]$ \\
        \hline
        \rule{0pt}{3.2ex}%
        \multirow{4}{*}{\BdjpsiKs} & 2022 & $18$ & $0.11$ & $1.9$ \\
        & 2023 & $13$ & $0.15$ & $1.9$ \\
        & 2024 & $13$ & $0.12$ & $1.6$ \\
        & 2025--26 & $12$ & $0.13$ & $1.5$ \\
        [\cmsTabSkip]
        \multirow{4}{*}{\BsjpsiKs} & 2022 & $74$ & $0.11$ & $8.2$ \\
        & 2023 & $76$ & $0.10$ & $7.9$ \\
        & 2024 & $73$ & $0.11$ & $8.0$ \\
        & 2025--26 & $73$ & $0.10$ & $7.2$ \\
    \end{tabular}
    \label{tab:tag-years}
\end{table}

\section{Signal density evaluation}
\label{sec:cow}

Signal and background contributions are separated through an extended unbinned maximum likelihood fit to the \B-candidate mass distribution of all selected candidates, regardless of their tagging status.
The fitted mass model is then used to construct event weights in the mass variable that isolate the signal contribution in the decay time distribution, thereby avoiding any parametric modeling of the background in decay time.
The weights are obtained using the custom orthogonal weight functions (COWs) method~\cite{DEMBINSKI2022167270}, which generalizes the \textit{sPlot} formalism~\cite{Pivk:2004ty} to cases where the discriminating and control variables are not factorized.
For each fitted mass component $k$, the method defines a weight function $w_k(m) = \sum_l A_{kl}g_l(m)/I(m)$, where the sum runs over all fitted mass components, $g_l(m)$ are their probability density functions (pdfs) in the discriminating variable, $I(m)$ is a positive function of the mass, referred to as the variance function, whose choice is discussed below, and $A=W^{-1}$ is the inverse of the matrix $W_{kl} = \int \rd{m}\, g_k(m)\, g_l(m) / I(m)$.
By construction, these weights satisfy $\int \rd{m}\, w_k(m)\, g_l(m) = \delta_{kl}$, so that weighting the data by $w_k$ projects out the density of component $k$ in the control variable while canceling all other components on average.
Separate sets of weights are computed for the \BdjpsiKs and \BsjpsiKs components.

\begin{figure} [!ht]
  \centering
  \includegraphics[width=0.48\textwidth]{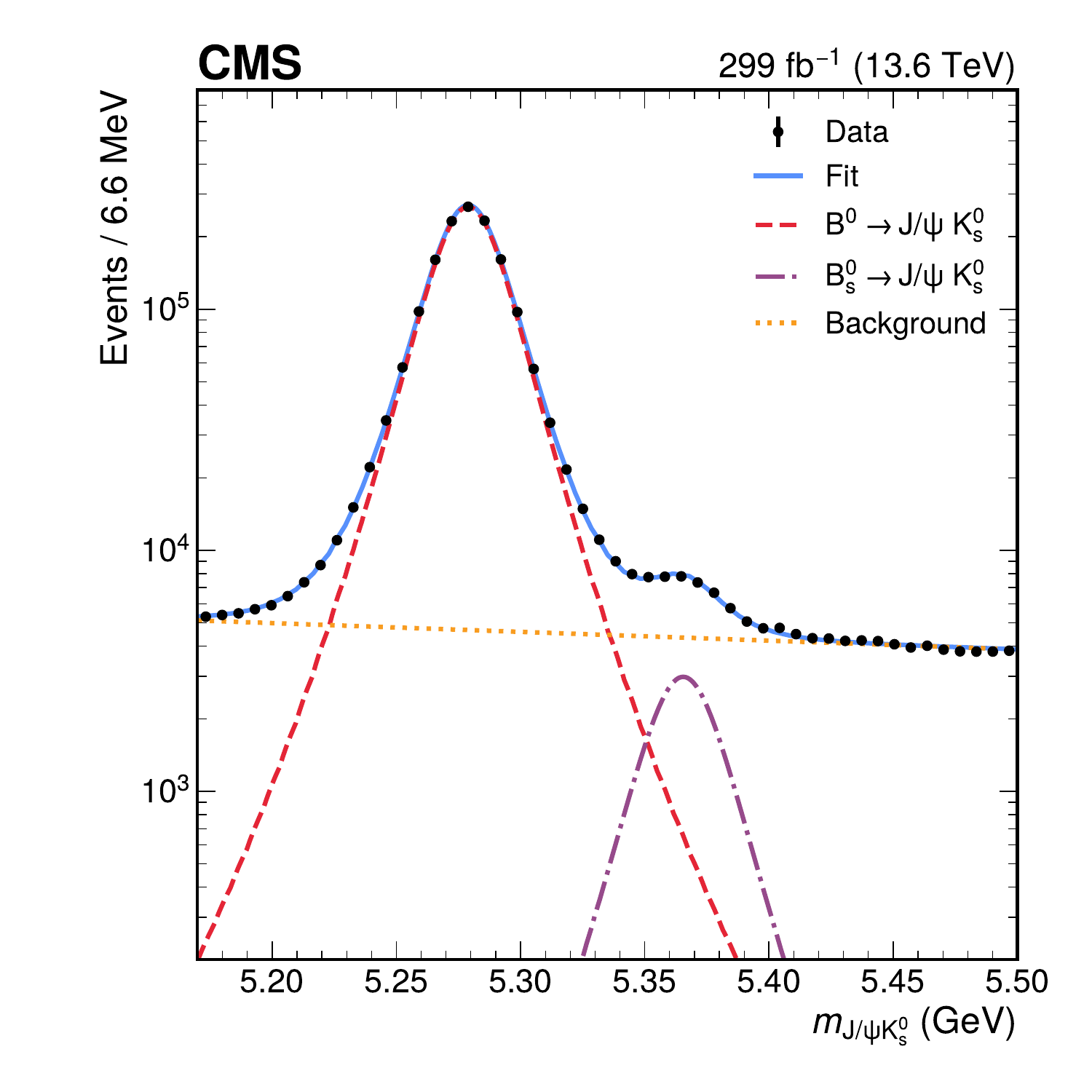}
  \caption{Mass distribution of the selected candidates, with the result of the fit overlaid.
  The signal components are shown by the dashed red (\BdjpsiKs) and dot-dashed violet (\BsjpsiKs) lines, while the combinatorial background is shown by the dotted orange line.}
  \label{fig:cow_mass}
\end{figure}

The invariant mass distributions of the \BdjpsiKs and \BsjpsiKs signals are modeled using Johnson $\JohnsonSU$ distributions~\cite{Johnson:1949zj}.
Since the \BsjpsiKs yield is much smaller than the \BdjpsiKs yield and its peak shape cannot be determined precisely on its own, all shape parameters are common to the two signal components and are primarily constrained by the \BdjpsiKs peak, while the peak positions are allowed to float independently.
The combinatorial background mass shape is described by an exponential function.
A dedicated study of the potential peaking background from $\PGLzb \to \jpsi\,\Pp\Pgpm$, with the proton reconstructed under the pion mass hypothesis, finds no evidence for a significant contribution.
Shape parameters and yields are fitted independently for each data-taking period.
The resulting mass fit for the merged data set is shown in Fig.~\ref{fig:cow_mass}.
In total, \nBd \BdjpsiKs and \nBs \BsjpsiKs signal candidates are obtained.

The choice of the COW variance function $I(m)$ affects the variance of the weights, and hence the statistical precision of the weighted distribution, while the orthogonality conditions used to separate the different mass components are preserved for any positive $I(m)$.
Among the possible choices of $I(m)$, the one that minimizes the variances of the estimated component fractions is obtained from the mass spectrum after weighting events by $1/\varepsilon^2(m,\,t)$, where $\varepsilon(m,\,t)$ is the signal efficiency as a function of mass and decay time~\cite{DEMBINSKI2022167270}.
However, since the signal efficiency map derived from simulation is not populated in the mass sidebands, this choice leads to numerical instabilities across the full mass range.
This is particularly problematic in this analysis, as the \BsjpsiKs peak lies in the high-mass tail of the \BdjpsiKs peak and cannot be excluded from the fit range.
The alternative COW prescription described in Ref.~\cite{DEMBINSKI2022167270} is therefore adopted, taking $I(m)$ as the fitted overall shape of the efficiency-corrected mass spectrum. This shape is parameterized as a linear combination of the mass-component pdfs, with coefficients given by the maximum likelihood estimates of the component fractions.
This provides a smooth analytical form that is well-behaved across the entire mass range, including the background-dominated sidebands.

\begin{figure} [!ht]
  \centering
    \includegraphics[width=.48\textwidth]{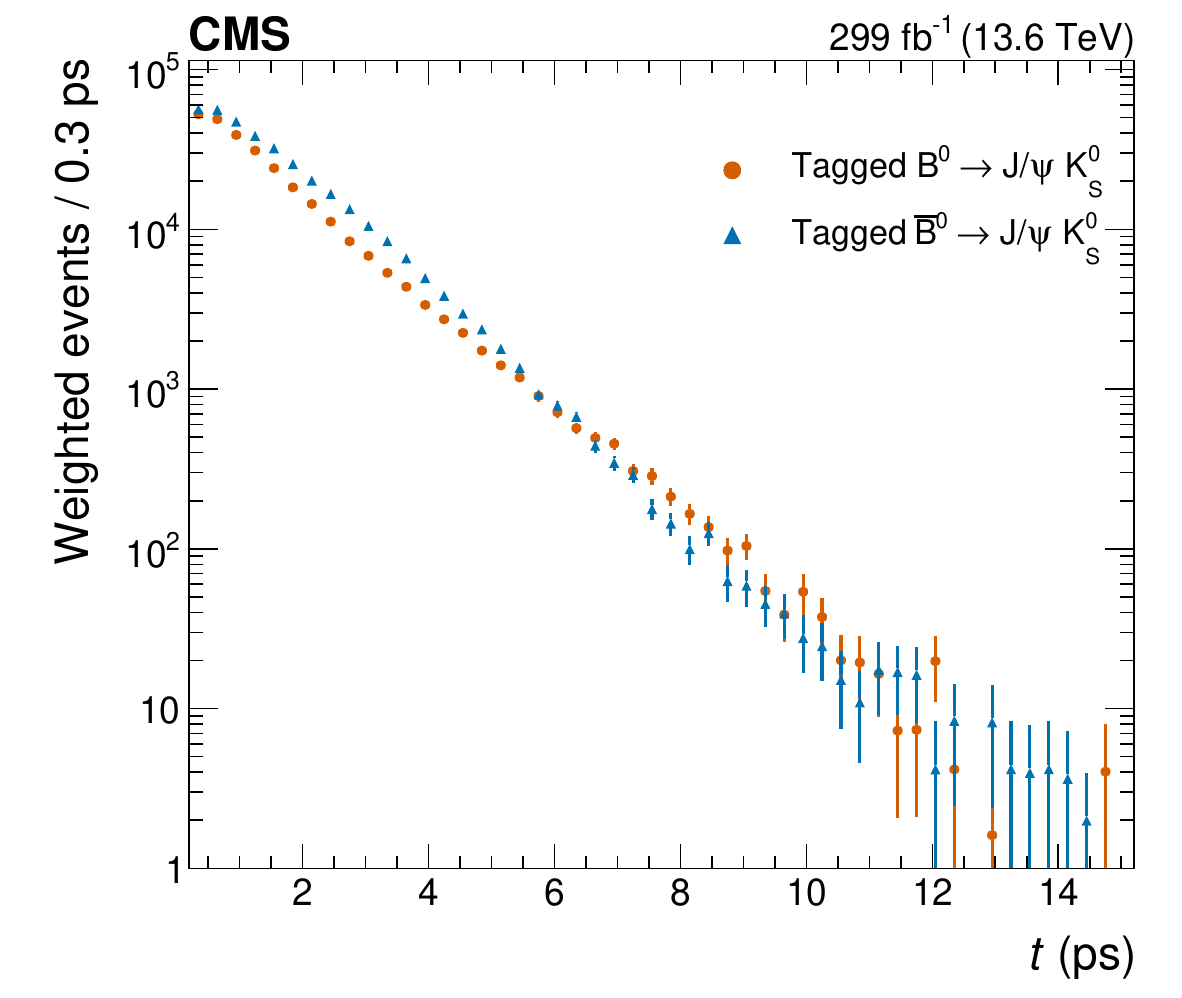}
    \includegraphics[width=.48\textwidth]{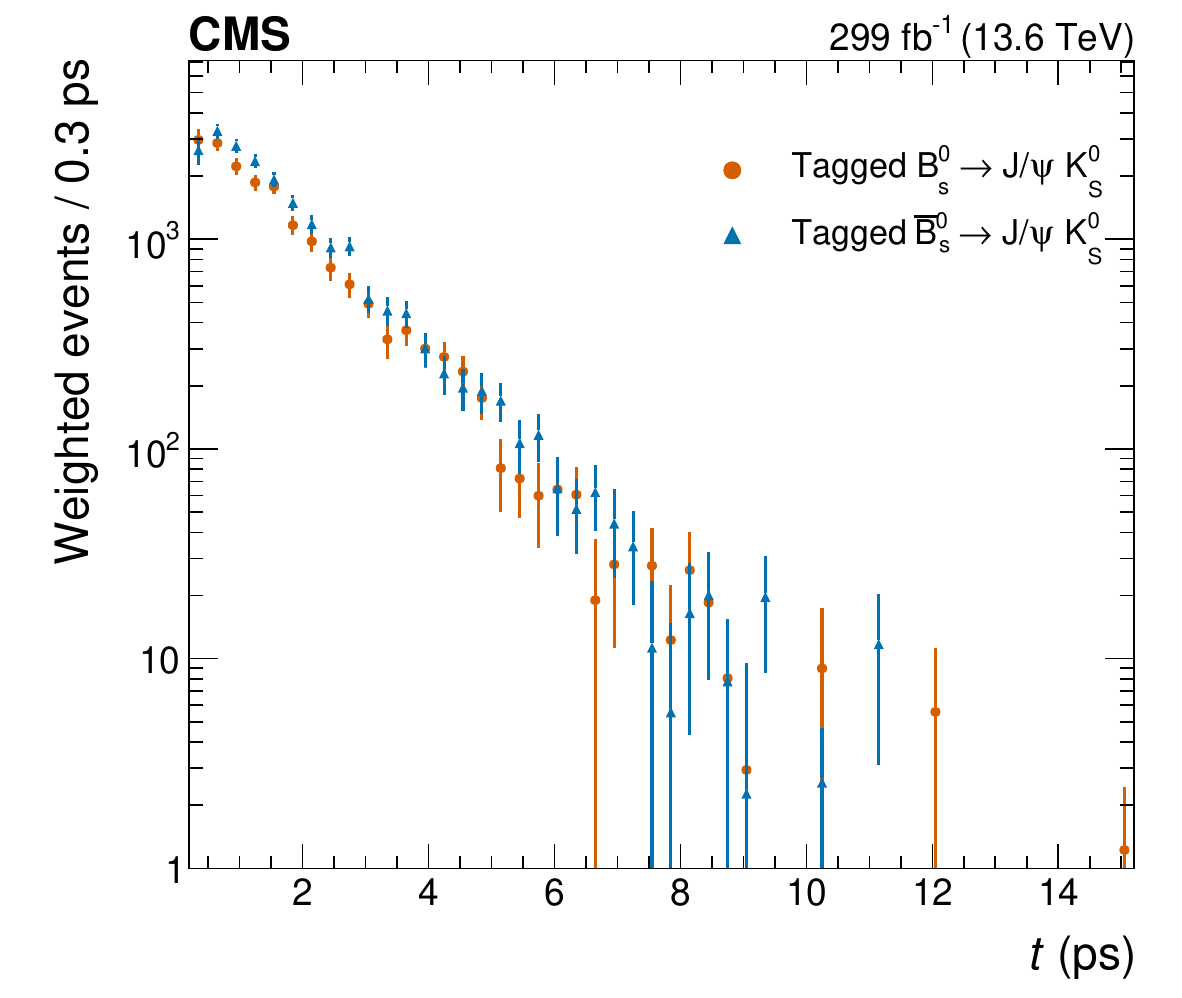}
  \caption{Reconstructed proper decay time distribution of the selected candidates, COW-weighted for the \Bd (\cmsLeft) and \Bs (\cmsRight) hypotheses.
  Only candidates tagged as \B (circles) and \Bbar (triangles) are shown.}
  \label{fig:t}
\end{figure}

The signal efficiency $\varepsilon(m,\,t)$ used in this procedure is extracted from dedicated simulated samples with all signal selection requirements removed and parameterized in a $30 \times 30$ histogram in $m$ and $t$.
It is evaluated separately for 2022 and 2023, and shared for the 2024 and 2025--26 periods in the absence of dedicated simulations for the latter period.
To reduce statistical uncertainties in the \BsjpsiKs weights, the $I(m)$ estimation and efficiency extraction for that mode are performed using the combined data set from all years.
The decay time distributions for tagged \B and \Bbar decays, weighted by the obtained COW weights, are shown in Fig.~\ref{fig:t}, where the oscillatory time dependence of the \CP asymmetry is already visible for the \Bd mode.
The statistical uncertainty associated with the finite precision of the COW weights is propagated into the final result, as described in Section~\ref{sec:syst}.

\section{Extraction of \texorpdfstring{\CP}{CP}-violating parameters}
\label{sec:fit}

The \CP-violating parameters are extracted from a fit to the time-dependent \CP asymmetry, constructed separately from the COW-weighted flavor-tagged candidates for the \BdjpsiKs and \BsjpsiKs modes.
Uncertainties associated with the common COW signal separation are propagated separately as systematic uncertainties.

The decay time distribution is divided into bins, and in each bin $j$ the \CP asymmetry is estimated using the minimum variance linear estimator
\begin{equation}
    \Aobs(t_j) = - \frac{\sum\limits_{i \in j} \xi_{\text{tag},\,i}\, w_i\, \mathcal{D}_i}{\sum\limits_{i \in j} w_i\, \mathcal{D}_i^2},
\end{equation}
where the sums run over the tagged candidates $i$ in bin $j$, $w_i$ is the COW event weight, $\xi_{\text{tag},\,i}=+1\,(-1)$ denotes a \B (\Bbar) tagging decision, and $\mathcal{D}_i = \mathcal{D}_{\text{tag},\,i} \times \mathcal{D}_{\text{time},\,i}$ is the total per-event dilution, defined as the product of the tagging dilution $\mathcal{D}_{\text{tag},\,i} = 1-2\omega_{\text{tag},\,i}$, obtained from the calibrated per-event mistag probability, and the decay time dilution $\mathcal{D}_{\text{time},\,i} = \exp[{-(\sigma_{\text{eff},\,i}\,\Dmsd)^2/2}]$, obtained from the calibrated time resolution, with \Dm and \Dms used for the \BdjpsiKs and \BsjpsiKs modes, respectively.
The decay time $t_j$ associated with bin $j$ is the weighted mean decay time of its candidates, using as weight the product of the COW signal weight and the squared total dilution, which reflects their statistical contribution to the estimator.
The fit described below evaluates the expected asymmetry at $t_j$.

For the \BdjpsiKs mode, the measured \CP asymmetry is fitted with
\ifthenelse{\boolean{cms@external}}{
\begin{equation}
\begin{split}
    & \Aobs(t) = \Aprod + \Atag \\
    & \quad + \frac{\SBd \sin(\Dm\, t) -  \CBd \cos(\Dm\, t)}{\cosh(\DG\, t/2) + \sqrt{\smash[b]{1-\SBd^2-\CBd^2}}\, \sinh(\DG\, t/2)},
\end{split}
    \label{eq:fit}
\end{equation}
}{
\begin{equation}
    \Aobs(t) = \Aprod + \Atag + \frac{\SBd \sin(\Dm\, t) -  \CBd \cos(\Dm\, t)}{\cosh(\DG\, t/2) + \sqrt{\smash[b]{1-\SBd^2-\CBd^2}}\, \sinh(\DG\, t/2)},
    \label{eq:fit}
\end{equation}
}
where \SBd and \CBd are the parameters of interest, while the coefficient $D_f$ of Eq.~(\ref{eq:acp}) is expressed as $\sqrt{\smash[b]{1-\SBd^2-\CBd^2}}$, taking the positive root, as expected in the SM and favored by the world-average measurements~\cite{PDG}.
Here, \Aprod and \Atag are the production and tagging efficiency asymmetries, respectively.
The production asymmetry is not directly measured; instead, a value of $\Aprod = (0.00 \pm 0.54)\%$ is used, where the uncertainty, chosen conservatively as the sum in quadrature of the central value and uncertainty of the only available measurement in a similar pseudorapidity range~\cite{Aaboud2016}, also covers predictions from simulations.
This conservative treatment accounts for the possibility that the same contributions from physics beyond the SM probed in the signal channel also affect the \Bdjpsikstar channel used in the external determination of \Aprod.
In that case, the central value of that determination could include a signal-like direct \CP asymmetry rather than a genuine production asymmetry, motivating the enlarged uncertainty.
The nuisance parameters \Aprod, \Atag, \DG, and \Dm are each constrained with Gaussian pdfs according to their respective uncertainties, using world-average values for the \Bd system parameters~\cite{PDG}.
The fit is implemented as a $\chi^2$ minimization using the \textsc{RooFit} 
framework~\cite{Verkerke:2003ir}.
The remaining systematic uncertainties are described in Section~\ref{sec:syst}.

Because of the rapid \Bs flavor oscillation and the limited signal yield, the \BsjpsiKs fit is performed by folding all events within a single oscillation period, using the folded decay time
\begin{equation}
    \tilde{t} = (t - t_0)\mod{2\pi/\Dms},
\end{equation}
where $t_0 = 0.2\unit{ps}$ is the lower decay time requirement imposed in the event selection and \Dms is taken from the world average~\cite{PDG}.

The \CP asymmetry is measured in six equally sized bins of the folded decay time $\tilde{t}$.
Since \mbox{$\DGs \neq 0$}, the \CP asymmetry is not strictly periodic, but the resulting deviation is found to be negligible with respect to the statistical precision achievable with this data set.
The production and tagging efficiency asymmetry terms, analogous to \Aprod and \Atag in Eq.~(\ref{eq:fit}), are neglected in the \Bs fit, as was done in a previous study~\cite{CMS:2024znt}.
Since the \Bs oscillation period is short compared with the \Bs lifetime, the folded decay time distribution is almost uniform, so that the constant offset induced by these asymmetries is nearly orthogonal to the sine and cosine terms and has a negligible effect on \SBs and \CBs.
The \BsjpsiKs asymmetry is described by the same functional form as for the \BdjpsiKs mode reported in Eq.~(\ref{eq:fit}), replacing the corresponding parameters with \SBs, \CBs, \Dms, and \DGs, and evaluated at $t = \tilde{t} + t_0$, so that the oscillation phase offset $\Dms\, t_0$ is retained.

\begin{figure}[!ht]
  \centering
  \includegraphics[width=0.48\textwidth]{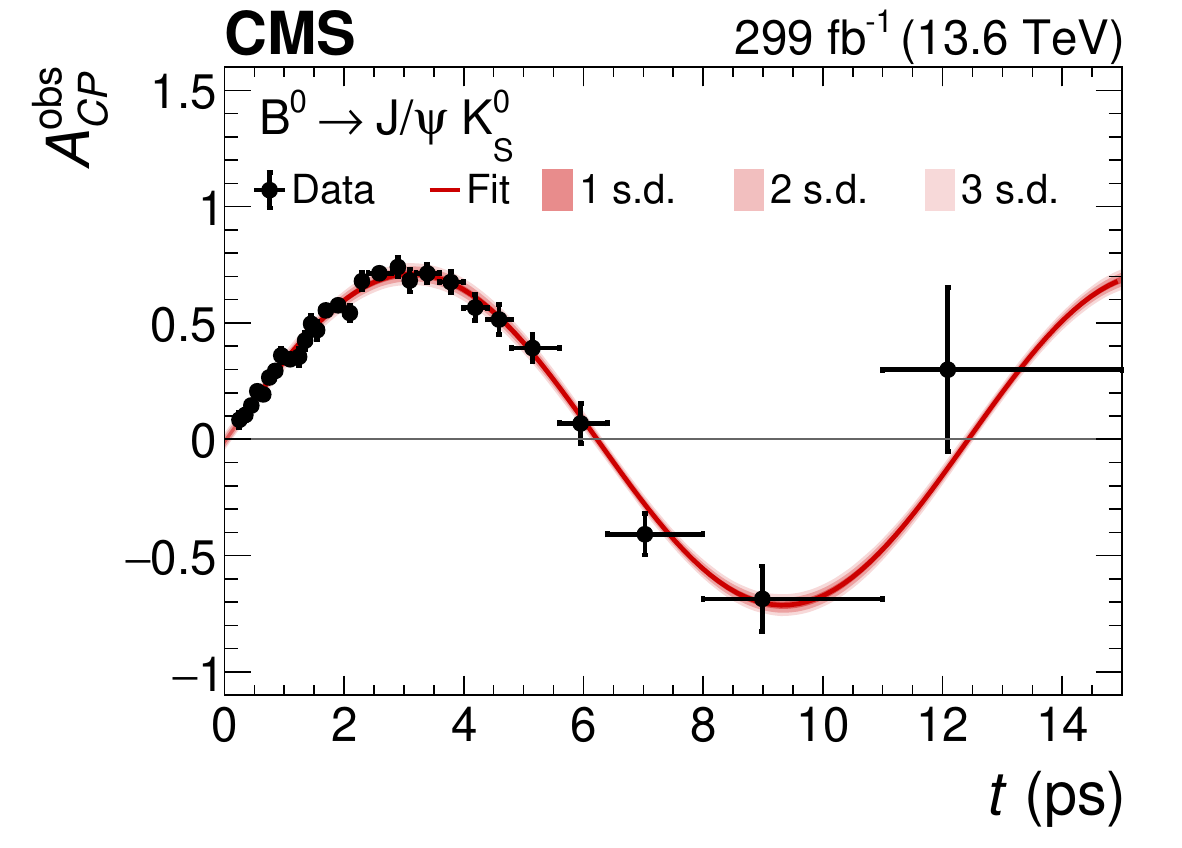}
  \includegraphics[width=0.48\textwidth]{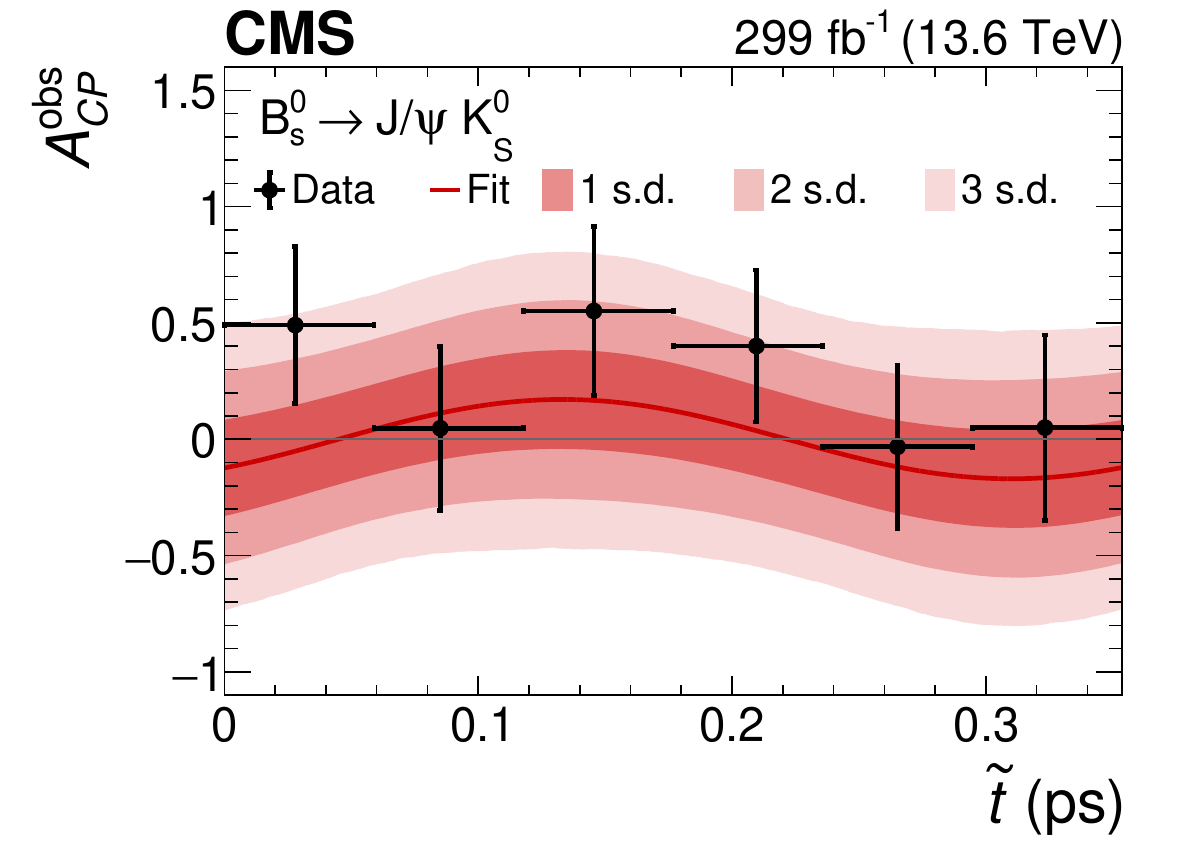}
  \caption{Time-dependent \CP asymmetry in \BjpsiKs decays, with the result of the fit overlaid for the \BdjpsiKs (\cmsLeft) and \BsjpsiKs (\cmsRight) decay channels. The shaded bands indicate the one, two, and three standard deviation (s.d.) confidence intervals of the fitted function.}
  \label{fig:fit}
\end{figure}

The fit is validated using \Nboot bootstrap pseudo-experiments, in which the full fit procedure is repeated on data sets of the same size obtained by randomly resampling the original data, with each event allowed to be selected more than once.
The resulting distributions of the fitted parameters, expressed in units of the nominal statistical uncertainty, are used to check for fit bias and verify the coverage of the statistical uncertainties.
No significant overcoverage or undercoverage is found in either fit, and possible fit biases are treated as a systematic uncertainty, as described in Section~\ref{sec:syst}.
The fit model is further validated by performing fits independently on each data-taking period, by varying the binning and selection requirements, as well as with simulations.
All studies are consistent with the baseline result.
The results of the two fits, alongside the measured \CP asymmetries, are shown in Fig.~\ref{fig:fit}.
The fit results are found to describe the data well, with values of $\chi^2$ per number of degrees of freedom of $20/27$ and $5.3/4$ for the \Bd and \Bs fits, respectively.

\section{Systematic uncertainties}
\label{sec:syst}
Several sources of systematic uncertainty affecting the measured \CP-violating parameters are considered.
The different sources are assumed to be uncorrelated.
Three evaluation strategies are used depending on the nature of the source.
Uncertainties in the externally constrained parameters are implemented as Gaussian-constrained nuisance parameters profiled in the fit, and their impact is isolated by comparing the total fit covariance with that obtained when each corresponding nuisance parameter is fixed to its central value.
Statistical uncertainties from calibration and fit inputs that are not included as nuisance parameters in the \CP fit are propagated using 1000 pseudo-experiments for each uncertainty source.
In each pseudo-experiment, the parameters of the corresponding calibration or fit are varied jointly according to their estimated uncertainties and correlations, the associated per-event quantities are recomputed, and the full \CP measurement is repeated.
The standard deviation of the resulting distribution of each \CP-violating parameter is assigned as the corresponding systematic uncertainty.
Uncertainties related to model choices are assessed by testing a single alternative assumption; a systematic uncertainty is assigned only when the resulting shift exceeds $0.2\,\sigmastat$, a threshold chosen to avoid considering statistical fluctuations as systematic uncertainties; the shift is then taken as a symmetric uncertainty.
Possible biases in the fit procedure are evaluated using the bootstrap pseudo-experiments described in Section~\ref{sec:fit}, with the bias estimated as the difference between the mean of the bootstrap distribution and the nominal result.
When this difference exceeds its own statistical uncertainty, it is assigned as a systematic uncertainty.

The measurement depends on the values of \DG, \Dm, \DGs, \Dms, and \Aprod, each included in the fit as a profiled nuisance parameter.
These contributions do not scale with the data set size and represent a nonnegligible systematic uncertainty for the \Bd measurement, dominated by the uncertainty in \Aprod and \DG.
To facilitate a reinterpretation of the measurement with improved external constraints, a two-dimensional scan of \DG and \Aprod is performed over a $\pm2\sigma$ range around their central values in steps of $0.5\sigma$.
The fit is repeated at each point, with the other nuisance parameters still profiled and the remaining systematic uncertainties taken from the nominal result.
Since \DG and \Aprod are fixed in the scan, their associated systematic uncertainties are not included.
The resulting shifts in \SBd and \CBd with respect to the nominal result are reported in Tables~\ref{tab:scanS} and~\ref{tab:scanC}.

\begin{table*}[!ht]
  \centering
  \setlength{\tabcolsep}{4pt}
  \topcaption{Results for the \SBd parameter of the $(\DG,\,\Aprod)$ two-dimensional scan, given as differences with respect to the nominal result, $\SBd = \SBdVal$. The total uncertainty in \SBd is $0.014$ for all scan points, and the total
  correlation between \SBd and \CBd at fixed \DG and \Aprod is $0.34$.}
  \label{tab:scanS}
  \raisebox{-0.5\height}{\rotatebox{90}{$\DG\,[\text{ps}^{-1}]$}}
  \begin{tabular}{cccccccccc}
    & \multicolumn{9}{c}{$\Aprod\,[\%]$} \\
    & $-1.08$ & $-0.81$ & $-0.54$ & $-0.27$ & $\hphantom{+}0.00$ & $+0.27$ & $+0.54$ & $+0.81$ & $+1.08$ \\
    \hline
    $-0.0140$ & $\hphantom{+}0.000$ & $-0.002$ & $-0.005$ & $-0.008$ & $-0.010$ & $-0.013$ & $-0.016$ & $-0.019$ & $-0.022$ \\
    $-0.0105$ & $+0.003$ & $\hphantom{+}0.000$ & $-0.003$ & $-0.005$ & $-0.008$ & $-0.011$ & $-0.013$ & $-0.016$ & $-0.019$ \\
    $-0.0070$ & $+0.005$ & $+0.003$ & $\hphantom{+}0.000$ & $-0.003$ & $-0.005$ & $-0.008$ & $-0.011$ & $-0.013$ & $-0.016$ \\
    $-0.0035$ & $+0.008$ & $+0.005$ & $+0.002$ & $\hphantom{+}0.000$ & $-0.003$ & $-0.005$ & $-0.008$ & $-0.011$ & $-0.014$ \\
    $\hphantom{+}0.0000$ & $+0.011$ & $+0.007$ & $+0.005$ & $+0.002$ & $\hphantom{+}0.000$ & $-0.003$ & $-0.006$ & $-0.008$ & $-0.011$ \\
    $+0.0035$ & $+0.013$ & $+0.010$ & $+0.007$ & $+0.005$ & $+0.002$ & $\hphantom{+}0.000$ & $-0.003$ & $-0.006$ & $-0.008$ \\
    $+0.0070$ & $+0.016$ & $+0.013$ & $+0.010$ & $+0.007$ & $+0.005$ & $+0.002$ & $\hphantom{+}0.000$ & $-0.003$ & $-0.006$ \\
    $+0.0105$ & $+0.018$ & $+0.015$ & $+0.013$ & $+0.010$ & $+0.007$ & $+0.005$ & $+0.002$ & $-0.001$ & $-0.003$ \\
    $+0.0140$ & $+0.021$ & $+0.018$ & $+0.015$ & $+0.013$ & $+0.010$ & $+0.007$ & $+0.004$ & $+0.002$ & $-0.001$ \\
  \end{tabular}

  \vspace{2\baselineskip}
  \topcaption{Results for the \CBd parameter of the $(\DG,\,\Aprod)$ two-dimensional scan, given as differences with respect to the nominal result, $\CBd = \CBdVal$. The total uncertainty in \CBd is $0.013$ for all scan points, and the total
  correlation between \SBd and \CBd at fixed \DG and \Aprod is $0.34$.}
  \label{tab:scanC}
  \raisebox{-0.5\height}{\rotatebox{90}{$\DG\,[\text{ps}^{-1}]$}}
  \begin{tabular}{cccccccccc}
    & \multicolumn{9}{c}{$\Aprod\,[\%]$} \\
     &
    $-1.08$ & $-0.81$ & $-0.54$ & $-0.27$ & $\hphantom{+}0.00$ & $+0.27$ & $+0.54$ & $+0.81$ & $+1.08$ \\
    \hline
    $-0.0140$ & $-0.009$ & $-0.008$ & $-0.006$ & $-0.004$ & $-0.003$ & $-0.001$ & $\hphantom{+}0.000$ & $+0.002$ & $+0.003$ \\
    $-0.0105$ & $-0.008$ & $-0.007$ & $-0.005$ & $-0.004$ & $-0.002$ & $-0.001$ & $+0.001$ & $+0.002$ & $+0.004$ \\
    $-0.0070$ & $-0.008$ & $-0.006$ & $-0.004$ & $-0.003$ & $-0.001$ & $\hphantom{+}0.000$ & $+0.002$ & $+0.003$ & $+0.005$ \\
    $-0.0035$ & $-0.007$ & $-0.005$ & $-0.004$ & $-0.002$ & $-0.001$ & $+0.001$ & $+0.003$ & $+0.004$ & $+0.006$ \\
    $\hphantom{+}0.0000$ & $-0.006$ & $-0.005$ & $-0.003$ & $-0.001$ & $\hphantom{+}0.000$ & $+0.002$ & $+0.003$ & $+0.005$ & $+0.006$ \\
    $+0.0035$ & $-0.005$ & $-0.004$ & $-0.002$ & $-0.001$ & $+0.001$ & $+0.003$ & $+0.004$ & $+0.006$ & $+0.007$ \\
    $+0.0070$ & $-0.004$ & $-0.003$ & $-0.001$ & $\hphantom{+}0.000$ & $+0.002$ & $+0.003$ & $+0.005$ & $+0.007$ & $+0.008$ \\
    $+0.0105$ & $-0.004$ & $-0.002$ & $\hphantom{+}0.000$ & $+0.001$ & $+0.003$ & $+0.004$ & $+0.006$ & $+0.007$ & $+0.009$ \\
    $+0.0140$ & $-0.003$ & $-0.001$ & $\hphantom{+}0.000$ & $+0.002$ & $+0.003$ & $+0.005$ & $+0.007$ & $+0.008$ & $+0.010$ \\
  \end{tabular}
\end{table*}

Several sources of systematic uncertainty are associated with the COW background subtraction.
The sensitivity to the mass model is assessed using alternative signal parameterizations based on a Student $t$ distribution~\cite{Student:1908}, a combination of Student $t$ and Johnson $\JohnsonSU$ distributions, and a double Crystal Ball function~\cite{Oreglia:1980cs}, as well as a second-order Chebyshev polynomial for the background.
Only alternatives providing good fit quality and a Bayesian information criterion comparable to that of the nominal model are retained; no significant model dependence is observed.
The statistical uncertainties in the mass fit parameters and the efficiency correction entering the COW variance function $I(m)$ are propagated using the pseudo-experiment procedure described above, and the sensitivity to the $I(m)$ functional form is assessed using an alternative parameterization of the signal component, similarly to the mass-model variations described above.

The statistical uncertainties of the decay time resolution calibration functions are propagated using the pseudo-experiment procedure described above, and the sensitivity to the calibration functional form is assessed by replacing the nominal parameterization with alternative shapes; no significant effect is observed for either source.

Several flavor tagging uncertainties are evaluated.
The tagging efficiency asymmetry \Atag is propagated as a profiled nuisance parameter.
The statistical uncertainties of the calibration functions, arising from both the data calibration on \BujpsiK decays and the simulation-based correction factors, are propagated using the pseudo-experiment procedure described above and represent one of the leading systematic contributions for the \Bd measurement.
The sensitivity to the calibration functional form is assessed by replacing the nominal function with the second-best of the first-order polynomial parameterizations, according to the Bayesian information criterion~\cite{Schwarz_1978}.
For the \Bs mode, the simulation-based \Bu/\Bs correction of the SS tagger is assessed by repeating the fit with this correction removed; the resulting shifts are $\order{0.01}$ for both \SBs and \CBs, both below the $0.2\,\sigmastat$ threshold mentioned above, and no additional uncertainty is assigned.

\newcommand{\tabSyst}{%
\begin{table*}[!ht]
  \centering
  \topcaption{Summary of the systematic uncertainties in the \CP-violating parameters.
  The dashes (\NA) indicate that the corresponding source is not applicable.
  Statistical uncertainties are also presented to ease comparisons.}
  \begin{tabular}{lcccc}
    \rule[-1.8ex]{0pt}{0pt}%
    & \SBd & \CBd & \SBs & \CBs \\
    \hline
    \rule{0pt}{3.2ex}%
    Statistical uncertainty & \SBdStatVal   & \CBdStatVal   & \SBsStatVal   & \CBsStatVal \\
    [\cmsTabSkip]
    Fit bias                & \SBdSystBias  & \CBdSystBias  & \SBsSystBias  & \CBsSystBias \\
    $\DGsd$    & \SBdSystDG    & \CBdSystDG    & \SBsSystDG    & \CBsSystDG \\
    $\Dmsd$        & \SBdSystDm    & \CBdSystDm    & \SBsSystDm    & \CBsSystDm \\
    \Aprod                  & \SBdSystAprod & \CBdSystAprod & \SBsSystAprod & \CBsSystAprod \\
    Signal extraction       & \SBdSystSig   & \CBdSystSig   & \SBsSystSig   & \CBsSystSig \\
    Time resolution         & \SBdSystReso  & \CBdSystReso  & \SBsSystReso  & \CBsSystReso \\
    Flavor tagging         & \SBdSystTag   & \CBdSystTag   & \SBsSystTag   & \CBsSystTag \\
    Kaon regeneration       & \SBdSystRegen & \CBdSystRegen & \SBsSystRegen & \CBsSystRegen \\
    [\cmsTabSkip]
    Total systematic uncertainty & \SBdSystVal   & \CBdSystVal   & \SBsSystVal   & \CBsSystVal \\
  \end{tabular}
  \label{tab:syst-tot}
\end{table*}
}
\ifthenelse{\boolean{cms@external}}{\tabSyst}{}

Neutral kaons produced in \BjpsiKs decays traverse detector material before decaying and the difference in strong-interaction cross sections of $\PKz$ and $\PAKz$ on nuclei induces coherent $\PKzL$--$\Ks$ mixing.
This effect, known as kaon regeneration~\cite{Good:1961ik}, modifies the effective \CP-violating parameters.
Its magnitude is evaluated using simulated events to track the \Ks trajectory through the detector material layer by layer and compute per-event corrections to $S$ and $C$, using the measured neutral-kaon interaction amplitudes~\cite{Gsponer:1978dt}.
These corrections are applied to simulated signal samples to estimate the effect on the extracted \CP-violating parameters.
The resulting shift is of the order of $3\times10^{-4}$, more than an order of magnitude below the statistical uncertainty, and is treated as negligible.

A full breakdown of the systematic uncertainties is given in Table~\ref{tab:syst-tot}.

\ifthenelse{\boolean{cms@external}}{}{\tabSyst}

\section{Results}
\label{sec:results}
The measured values of the \CP-violating parameters are
\begin{alignat*}{5}
    \SBd &= \hphantom{-}\SBdVal  &\;\pm\;& \SBdStatVal\stat & \;\pm\; & \SBdSystVal\syst, \\
    \CBd &= \hphantom{-}\CBdVal  &\;\pm\;& \CBdStatVal\stat & \;\pm\; & \CBdSystVal\syst, \\
    \SBs &= \SBsVal              &\;\pm\;& \SBsStatVal\stat & \;\pm\; & \SBsSystVal\syst, \\
    \CBs &= \CBsVal              &\;\pm\;& \CBsStatVal\stat & \;\pm\; & \CBsSystVal\syst.
\end{alignat*}
In all cases, the total uncertainty is dominated by its statistical component.
The correlations between the uncertainties of all extracted parameters are reported in Table~\ref{tab:corr}.
The statistical correlations between the \Bd and \Bs results are evaluated using 1000 paired bootstrap pseudo-experiments, in which the same resampled event set is used for both fits.
Systematic correlations between the two results are neglected, as the \Bs result is dominated by statistical uncertainties.
Correlations are found to be negligible, except between the \SBd and \CBd parameters.

\begin{table}[!ht]
    \centering
    \topcaption{Matrix of the correlations of the total uncertainties between pairs of parameters.}
    \begin{tabular}{lrrrr}
        \rule[-1.8ex]{0pt}{0pt}%
             & \SBd & \CBd     & \SBs        & \CBs \\
        \hline
        \rule{0pt}{3.2ex}%
        \SBd & 1.00 & \SCBdRho & \SSRho      & \SBdCBsRho \\
        \CBd &      & 1.00     & \SBsCBdRho  & \CCRho \\
        \SBs &      &          & 1.00        & \SCBsRho \\
        \CBs &      &          &             & 1.00 \\
    \end{tabular}
    \label{tab:corr}
\end{table}

For the \BdjpsiKs mode, the parameter \SBd, which in the SM equals \sinTwoBeta up to penguin contributions of the order of 0.01, is consistent with the SM-based predictions from global CKM fits, $\sinTwoBeta = \SBdUTfit$~\cite{ref:UTfit25} and $\SBdCKMfitter$~\cite{ref:Charles11prd}, and with the current average of \BdjpsiKs measurements, $\sinTwoBeta = \SBdWA$~\cite{HFLAV:2024ctg}.
The precision of this measurement exceeds that of both fits and is comparable to that of the LHCb measurement~\cite{LHCb:2023zcp}, the most precise to date.
Continuing the pattern of previous measurements~\cite{BaBar:2009byl, Belle:2012paq, Belle-II:2024lwr, LHCb:2023zcp}, the measured value lies below the SM-based expectation.
The direct \CP violation parameter \CBd is consistent with zero, as expected in the SM.

For the \BsjpsiKs mode, \CBs is consistent with no direct \CP violation and \SBs is consistent with the tree-level SM expectation of $\SBs \approx -0.04$~\cite{ref:UTfit25, ref:Charles11prd, PDG}.
This is the most precise measurement of \CP violation in \BsjpsiKs decays to date, the uncertainty in \SBs being a factor of two smaller than in the only previous measurement~\cite{Aaij2015}.

\begin{figure}[!ht]
    \centering
    \includegraphics[width=0.48\textwidth]{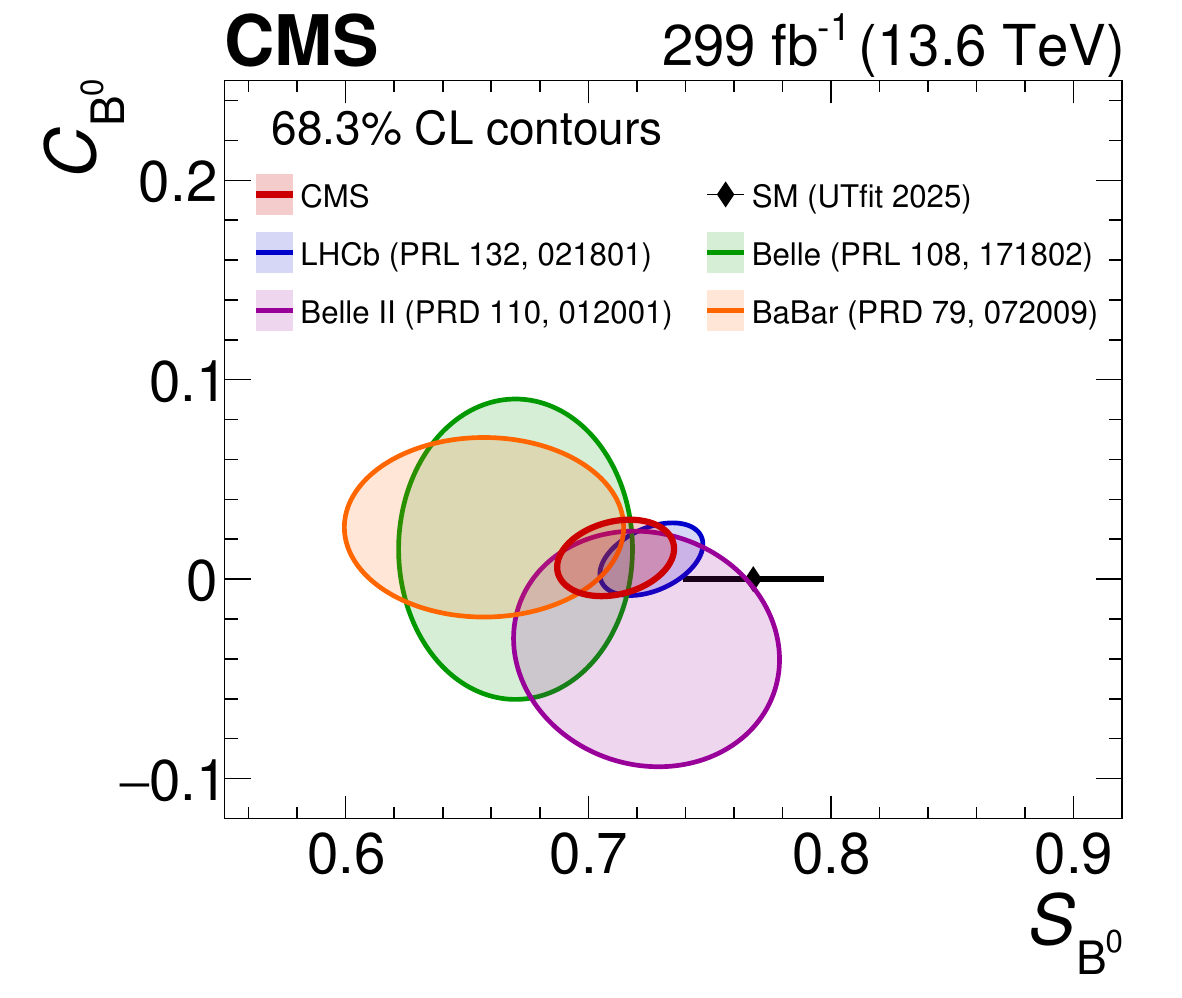}
    \includegraphics[width=0.48\textwidth]{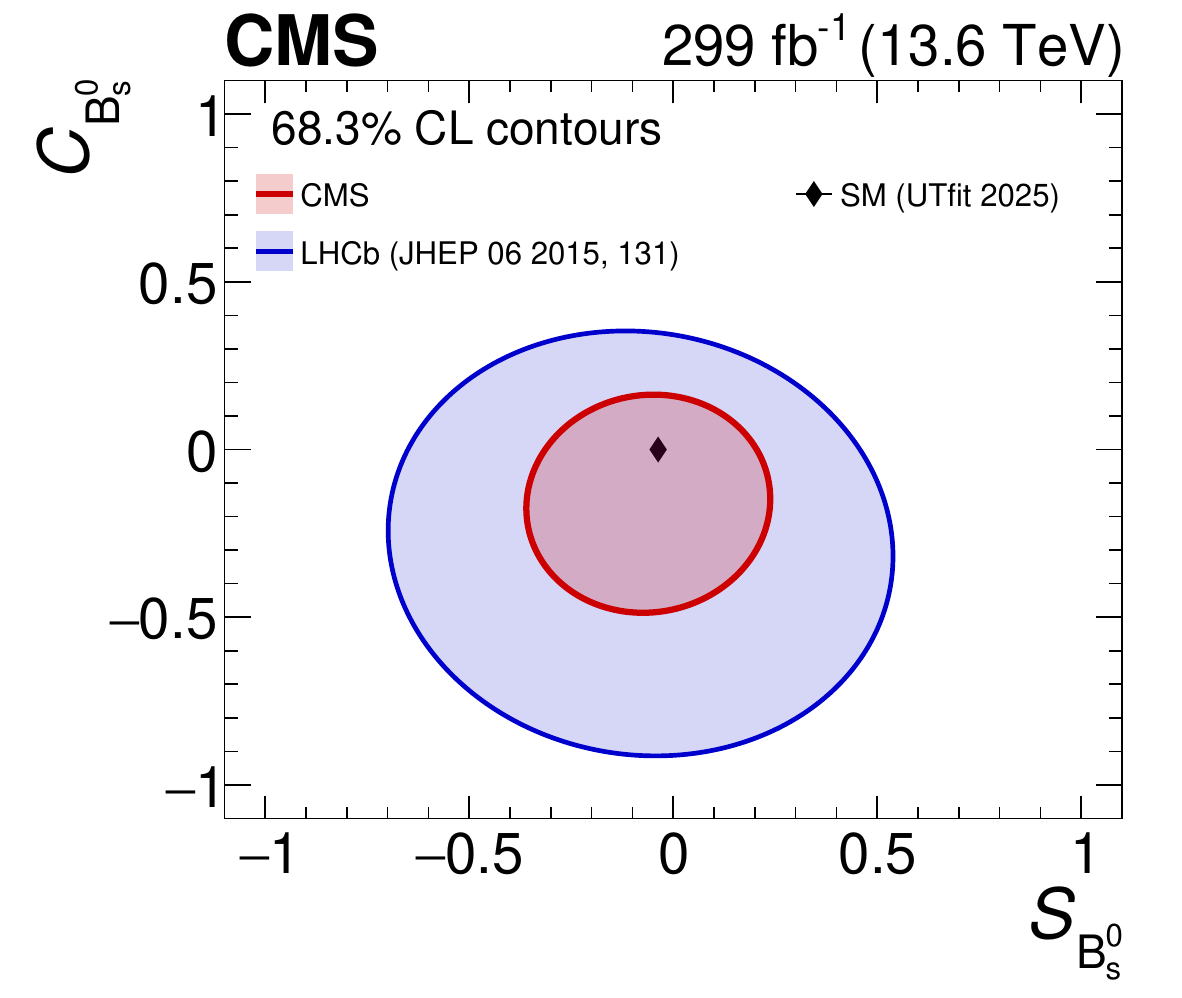}
    \caption{Two-dimensional ($S$, $C$) 68.3\% \CL contours obtained from this measurement compared with the latest SM-based predictions~\cite{ref:UTfit25} and the latest experimental results from BaBar~\cite{BaBar:2009byl}, Belle~\cite{Belle:2012paq}, Belle~II~\cite{Belle-II:2024lwr}, and LHCb~\cite{LHCb:2023zcp, Aaij2015}. The \cmsLeft and \cmsRight plots correspond to the \BdjpsiKs and \BsjpsiKs measurements, respectively.}
    \label{fig:comparison}
\end{figure}

The results are compared with previous measurements and SM-based predictions using two-dimensional $(S,\,C)$ confidence contours in Fig.~\ref{fig:comparison}.
Tabulated results are provided in the HEPData record for this analysis~\cite{hepdata}.

\section{Summary}
\label{sec:summary}

The time-dependent \CP violation in \BdjpsiKs and \BsjpsiKs decays is measured, using samples of proton-proton collisions at $\sqrt{s} = 13.6\TeV$ collected with the CMS detector between 2022 and 2026, corresponding to an integrated luminosity of \LintValUnit.
The \CP-violating parameters $S$ and $C$, describing mixing-induced and direct \CP violation, respectively, are extracted from fits to the time-dependent \CP asymmetry constructed from approximately 1.5 million \Bd and $17\,000$ \Bs signal candidates.
The flavor of the \B meson at production is determined using a novel flavor-tagging framework based on the Particle Transformer architecture, comprising opposite-side muon, electron, and jet taggers together with a same-side tagger for the \Bs mode.
Background contributions are statistically subtracted using the custom orthogonal weight functions technique, thereby avoiding any explicit modeling of background distributions in the observables.
The measured values are $\SBd = \SBdVal \pm \SBdStatVal\stat \pm \SBdSystVal\syst$, $\CBd = \CBdVal \pm \CBdStatVal\stat \pm \CBdSystVal\syst$, $\SBs = \SBsVal \pm \SBsStatVal\stat \pm \SBsSystVal\syst$, and $\CBs = \CBsVal \pm \CBsStatVal\stat \pm \CBsSystVal\syst$.
All results are consistent with predictions based on the standard model (SM) and with previous results.
The \SBd measurement is more precise than the SM-based predictions from global CKM fits and, continuing the pattern of previous measurements, lies below them.
The precision of the \Bd results is comparable to that of the most precise previous measurement, while the uncertainties in the \Bs results are a factor of two smaller than those of the only previous measurement.
The simultaneous measurement of both modes within a single experiment provides experimental input for future constraints on penguin-induced shifts in the interpretation of \sinTwoBeta.
By extending precision tests of the SM across the \Bd and \Bs meson systems, this measurement further constrains possible contributions from physics beyond the SM to quark flavor-changing processes.

\begin{acknowledgments}
We congratulate our colleagues in the CERN accelerator departments for the excellent performance of the LHC and thank the technical and administrative staffs at CERN and at other CMS institutes for their contributions to the success of the CMS effort. In addition, we gratefully acknowledge the computing centers and personnel of the Worldwide LHC Computing Grid and other centers for delivering so effectively the computing infrastructure essential to our analyses. Finally, we acknowledge the enduring support for the construction and operation of the LHC, the CMS detector, and the supporting computing infrastructure provided by the following funding agencies: SC (Armenia), BMFWF and FWF (Austria); FNRS and FWO (Belgium); CNPq, CAPES, FAPERJ, FAPERGS, and FAPESP (Brazil); MES and BNSF (Bulgaria); CERN; CAS, MoST, and NSFC (China); MINCIENCIAS (Colombia); MSES and CSF (Croatia); RIF (Cyprus); SENESCYT (Ecuador); ERC PRG and PSG, TARISTU24-TK10 and MoER TK202 (Estonia); Academy of Finland, MEC, and HIP (Finland); CEA and CNRS/IN2P3 (France); SRNSF (Georgia); BMFTR, DFG, and HGF (Germany); GSRI (Greece); MATE and NKFIH (Hungary); DAE and DST (India); IPM (Iran); SFI (Ireland); INFN (Italy); MSIT and NRF (Republic of Korea); MES (Latvia); LMTLT (Lithuania); MOE and UM (Malaysia); BUAP, CINVESTAV, CONACYT, LNS, SEP, and UASLP-FAI (Mexico); MOS (Montenegro); MBIE (New Zealand); PAEC (Pakistan); MSHE, NSC, and NAWA (Poland); FCT (Portugal); MESTD (Serbia); MICIU/AEI and PCTI (Spain); MOSTR (Sri Lanka); Swiss Funding Agencies (Switzerland); NSTC (Taiwan); MHESI (Thailand); TUBITAK and TENMAK (T\"{u}rkiye); NASU (Ukraine); STFC (United Kingdom); DOE and NSF (USA).

\begin{sloppypar}
\setlength\emergencystretch{\hsize}
\hyphenation{Rachada-pisek} Individuals have received support from the Marie-Curie programme and the European Research Council and Horizon 2020 Grant, contract Nos.\ 675440, 724704, 752730, 758316, 765710, 824093, 101115353, 101002207, 101001205, and COST Action CA16108 (European Union); the Leventis Foundation; the Alfred P.\ Sloan Foundation; the Alexander von Humboldt Foundation; the Science Committee, project no. 22rl-037 (Armenia); the Fonds pour la Formation \`a la Recherche dans l'Industrie et dans l'Agriculture (FRIA) and Fonds voor Wetenschappelijk Onderzoek contract No. 1228724N (Belgium); the Beijing Municipal Science \& Technology Commission, No. Z191100007219010, the Fundamental Research Funds for the Central Universities, the Ministry of Science and Technology of China under Grant No. 2023YFA1605804, the Natural Science Foundation of China under Grant No. 12535004, and USTC Research Funds of the Double First-Class Initiative No.\ YD2030002017 (China); the Ministry of Education, Youth and Sports (MEYS) of the Czech Republic; the Shota Rustaveli National Science Foundation (Georgia); the Deutsche Forschungsgemeinschaft (DFG), among others, under Germany's Excellence Strategy -- EXC 2121 ``Quantum Universe" -- 390833306, and under project number 400140256 - GRK2497; the Hellenic Foundation for Research and Innovation (HFRI), Project Number 2288 (Greece); the Hungarian Academy of Sciences, the New National Excellence Program - \'UNKP, the NKFIH research grants K 131991, K 138136, K 143460, K 143477, K 147557, K 146913, K 146914, K 147048, TKP2021-NKTA-64, 2026-4.1.1-MISSZI\'{O}K-2026-00005 and 2025-1.1.5-NEMZ\_KI-2025-00004, and MATE KKP and KKPCs Research Excellence and Flagship Research Groups grants (Hungary); the Council of Science and Industrial Research, India; ICSC -- National Research Center for High Performance Computing, Big Data and Quantum Computing, FAIR -- Future Artificial Intelligence Research, and CUP I53D23001070006 (Mission 4 Component 1), funded by the NextGenerationEU program, the Italian Ministry of University and Research (MUR) under Bando PRIN 2022 -- CUP I53C24002390006, PRIN PRIMULA 2022RBYK7T (Italy); the Latvian Council of Science; the Ministry of Science and Higher Education, project no. 2022/WK/14, and the National Science Center, contracts Opus 2021/41/B/ST2/01369, 2021/43/B/ST2/01552, 2023/49/B/ST2/03273, and the NAWA contract BPN/PPO/2021/1/00011 (Poland); the Funda\c{c}\~ao para a Ci\^encia e a Tecnologia (Portugal); the National Priorities Research Program by Qatar National Research Fund; MICIU/AEI/10.13039/501100011033, ERDF/EU, ``European Union NextGenerationEU/PRTR", projects PID2022-142604OB-C21, PID2022-139519OB-C21, PID2023-147706NB-I00, PID2023-148896NB-I00, PID2023-146983NB-I00, PID2023-147115NB-I00, PID2023-148418NB-C41, PID2023-148418NB-C42, PID2023-148418NB-C43, PID2023-148418NB-C44, PID2024-158190NB-C22, RYC2021-033305-I, RYC2024-048719-I, CNS2023-144781, CNS2024-154769 and Plan de Ciencia, Tecnolog{\'i}a e Innovaci{\'o}n de Asturias, Spain; the Chulalongkorn Academic into Its 2nd Century Project Advancement Project, the National Science, Research and Innovation Fund program IND\_FF\_68\_369\_2300\_097, and the Program Management Unit for Human Resources \& Institutional Development, Research and Innovation, grant B39G680009 (Thailand); the Eric \& Wendy Schmidt Fund for Strategic Innovation through the CERN Next Generation Triggers project under grant agreement number SIF-2023-004; the Kavli Foundation; the Nvidia Corporation; the SuperMicro Corporation; the Welch Foundation, contract C-1845; and the Weston Havens Foundation (USA).
\end{sloppypar}
\end{acknowledgments}\section*{Data availability} Release and preservation of data used by the CMS Collaboration as the basis for publications is guided by the  \href{https://doi.org/10.7483/OPENDATA.CMS.1BNU.8V1W}{CMS data preservation, re-use and open access policy}.

\bibliography{auto_generated}
\cleardoublepage \appendix\section{The CMS Collaboration \label{app:collab}}\begin{sloppypar}\hyphenpenalty=5000\widowpenalty=500\clubpenalty=5000\cmsinstitute{Yerevan Physics Institute, Yerevan, Armenia}
{\tolerance=6000
A.~Gevorgyan\cmsorcid{0000-0003-2751-9489}, A.~Hayrapetyan, V.~Makarenko\cmsorcid{0000-0002-8406-8605}, A.~Tumasyan\cmsAuthorMark{1}\cmsorcid{0009-0000-0684-6742}
\par}
\cmsinstitute{Institut f\"{u}r Hochenergiephysik, Vienna, Austria}
{\tolerance=6000
P.S.~Hussain\cmsorcid{0000-0002-4825-5278}, M.~Sonawane\cmsorcid{0000-0003-0510-7010}
\par}
\cmsinstitute{Marietta Blau Institute for Particle Physics, Vienna, Austria}
{\tolerance=6000
W.~Adam\cmsorcid{0000-0001-9099-4341}, L.~Benato\cmsorcid{0000-0001-5135-7489}, T.~Bergauer\cmsorcid{0000-0002-5786-0293}, M.~Dragicevic\cmsorcid{0000-0003-1967-6783}, S.~Gundacker\cmsorcid{0000-0003-2087-3266}, A.K.~Guven\cmsorcid{0009-0004-5670-5138}, M.~Jeitler\cmsAuthorMark{2}\cmsorcid{0000-0002-5141-9560}, N.~Krammer\cmsorcid{0000-0002-0548-0985}, A.~Li\cmsorcid{0000-0002-4547-116X}, D.~Liko\cmsorcid{0000-0002-3380-473X}, M.~Matthewman, A.~Pfeiffer\cmsorcid{0000-0001-5328-448X}, J.~Schieck\cmsAuthorMark{2}\cmsorcid{0000-0002-1058-8093}, R.~Sch\"{o}fbeck\cmsAuthorMark{2}\cmsorcid{0000-0002-2332-8784}, M.~Shooshtari\cmsorcid{0009-0004-8882-4887}, N.~Van~Den~Bossche\cmsorcid{0000-0003-2973-4991}, W.~Waltenberger\cmsorcid{0000-0002-6215-7228}, C.E.~Wulz\cmsAuthorMark{2}\cmsorcid{0000-0001-9226-5812}
% ...
\par}
$^{1}$Also at Yerevan State University, Yerevan, Armenia\\
$^{2}$Also at Technische Universit\"{a}t Wien, Vienna, Austria\\
% ...
\end{sloppypar}
\end{document}